\documentclass{JFM-FLM_Au}
\usepackage{graphicx}
\usepackage{amsmath}
\usepackage{booktabs}
\usepackage{xcolor}

\providecommand{\backsection}[2][]{\par\medskip\noindent{\small\textbf{#1.} #2\par}}
\newcommand{\fbpf}{f_{\mathit{BPF}}}
\newcommand{\zle}{z_{\mathit{LE}}}
\newcommand{\Vtip}{V_{\mathit{tip}}}
\newcommand{\cref}{c_{\mathit{ref}}}
\newcommand{\dB}{\,dB}
\newcommand{\gasym}{\mathcal{A}}

\makeatletter
\def\ps@headings{\let\@mkboth\markboth
  \def\@oddhead{\hfill{\itshape\@righttitle}\hfill}\def\@evenhead{\hfill{\itshape\@lefttitle}\hfill}%
  \def\@oddfoot{\hfill\thepage\hfill}\def\@evenfoot{\hfill\thepage\hfill}%
  \def\sectionmark##1{\markboth{##1}{}}\def\subsectionmark##1{\markright{##1}}}
\def\ps@titlepage{\leftskip\z@\let\@mkboth\@gobbletwo
  \def\@oddhead{}\def\@evenhead{}\def\@oddfoot{\hfill\thepage\hfill}\def\@evenfoot{\hfill\thepage\hfill}%
  \def\sectionmark##1{}\def\subsectionmark##1{}}
\usepackage{etoolbox}
\patchcmd{\@maketitle}{(Received xx; revised xx; accepted xx)}{}{}{\PackageError{arxiv}{patch failed}{}}
\makeatother

\lefttitle{S. Lee}
\righttitle{Vortex pairing and propeller--plate interaction noise}

\title{Onset of tip-vortex pairing and its effect on propeller--plate interaction noise}

\author{Seongkyu Lee\aff{1}}
\affiliation{\aff{1}Department of Mechanical and Aerospace Engineering, University of California, Davis, CA 95616, USA}
\corresau{Seongkyu Lee, \email{skulee@ucdavis.edu}}

\begin{document}
\maketitle

\begin{abstract}
The helical tip vortices of a hovering rotor are unstable to pairing, in which neighbouring vortices close on each
other. We show that a thin plate edge-on in the slipstream of a two-bladed propeller advances the onset of
pairing, and that this onset, before the vortices exchange places, radiates a tone at half the blade-passing
frequency, which a flow repeating every half revolution cannot produce. The onset is detected with the gap asymmetry,
the difference between the blades in the relative position of a vortex between its neighbours, zero for a
symmetric wake even when the spacing shrinks with depth. In scale-resolving simulations with identical blades and the
plate $0.25D$ below the disc ($D$ the diameter), the gaps alternate once the wake has passed the plate; those of the
isolated wake do not at this depth. The older vortex of each pair reaches the plate nearer the wall, its end
bends over and its wall-pressure footprint is lost, while that of the younger vortex runs the chord. The resulting
plate force at the shaft frequency radiates as a compact dipole, at 60\dB{}
against 63\dB{} measured by \citet{karimian2023}. At $0.10D$ the plate cuts the vortices before their gaps alternate,
and the blade-passing tone rises by 9\dB{} instead. The plate also radiates low-frequency broadband noise through its
net force. Its short spanwise coherence shows that this noise comes from small scales in the vortices, not from
pairing.
\end{abstract}

\section{Introduction}\label{sec:intro}

Electric vertical take-off aircraft and small unmanned aircraft are driven by several propellers that work close
to wings, booms and control surfaces, often in hover and over populated areas, and their noise is a recognised
obstacle to their use \citep{rizzi2020}; simulations of complete multirotor aircraft show how the rotors and
their interactions contribute to it \citep{jia2022}. The sound of an isolated rotor is well understood. It consists of
thickness and loading tones at multiples of the blade-passing frequency $\fbpf$ and of broadband self-noise of the
blades \citep{brentner2003}, and it has been documented for small rotors at static thrust
\citep{zawodny2016,tinney2018,gojon2021}. A surface in the slipstream changes it. \citet{zawodny2020} found that
an airframe arm close to a small rotor generates considerable tonal content at the harmonics of $\fbpf$ and can
radiate as much as the blades, or more. \citet{gojon2023} placed a beam close to two-, three- and four-bladed rotors
and found, for two blades, that the harmonics above the first rise by up to 30\dB{} while the blade-passing tone
and the high-frequency broadband noise are unchanged. In hover there is no free stream to carry the wake away, so
the tip vortices stay close to the rotor and to each other, and they reach a downstream surface at full strength.

The tip vortices are the main agent of this interaction. Pressure measurements on a wing in a propeller wake
show the tip vortex as a local region of low pressure that travels along the chord \citep{johnston1993}, and on a
pylon behind a tip-mounted propeller the tip vortex is the dominant source of the pressure fluctuations
\citep{sinnige2018}. What happens to the vortex itself has been studied for a single vortex cut by a blade and for
propeller wakes meeting a rudder or a wing. The response of the vortex to a blade that penetrates its core, and the force on the blade, were computed by
\citet{marshall1996}. In a viscous fluid the vortex lines are cut and reconnect with the vorticity of the blade
boundary layer, and vorticity generated at the wall takes part in the process \citep{liu2004,saunders2015}; if
the vortex carries an axial flow, the cut produces an impulsive force on the blade \citep{marshall1997,liu2004}. Reviews of these interactions are given by
\citet{rockwell1998} and \citet{coton2004}, and of the response of a wall boundary layer to a nearby vortex by
\citet{doligalski1994}. Behind a propeller, the helical tip vortices are severed at the leading edge of the
surface, their two parts travel along the two faces, and they rejoin behind it
\citep{felli2011rudder,muscari2017,felli2021}. The sound of a vortex cut at right angles was treated by
\citet{howe1989}, who found the surface force and the dipole it radiates for a rectilinear vortex and an airfoil,
and analytical models of this interaction for the blades of open rotors were developed by \citet{roger2014} and
\citet{quaglia2017}. Tip vortices also carry turbulence and wander \citep{devenport1996}, and the broadband sound
of their interaction with a leading edge is usually modelled as that of an airfoil in a turbulent stream
\citep{amiet1975}. These studies describe one vortex at a time, or a train of identical vortices. They do not
address a wake whose successive vortices differ.

\citet{karimian2023} measured the tip vortices of a two-bladed, 16-inch propeller in hover with hot wires, and the
sound power of the propeller alone and with a thin flat plate placed edge-on in the slipstream at two depths below
the disc. With the leading edge of the plate at a depth of one tenth of the diameter $D$, the blade-passing tone
rose by 11\dB{} and its next three harmonics by 24--33\dB{}. With the leading edge at $0.25D$ the blade-passing tone
hardly changed, but the spectrum contained a tone at $\fbpf/2$, the shaft frequency, only 7\dB{} below the
blade-passing tone, and another at $1.5\fbpf$. The authors observed that the two tip vortices merge near this depth
and attributed the tone to an asymmetry of the interaction, without identifying it. They also found an increase of
the broadband noise between 100\,Hz and 1\,kHz, which the leading-edge noise model reproduced in part.

A tone at the shaft frequency of a two-bladed rotor is not expected. If the blades are identical, the equations and
the boundary conditions are unchanged by a rotation of half a revolution, and a flow with the same symmetry loads
the plate only at even multiples of the shaft frequency, whatever the steady effect of the plate on the wake. A
half-$\fbpf$ tone therefore requires that the interaction of one blade's vortex differ from that of the other.
There are two ways for this to happen. The blades may differ, as real blades do to some degree. Or the flow may
leave the symmetric state for one that repeats only every revolution, a subharmonic state in which the two vortices
play different roles.

Such a state is known in free rotor wakes. A helical vortex is unstable to long-wave displacements
\citep{widnall1972,gupta1974,okulov2007}, and the most amplified modes bring neighbouring turns together: the
turns pair, orbit about each other and leapfrog \citep{felli2011,quaranta2015,leweke2016}. The pairing has been
observed behind propellers and turbine rotors in experiments \citep{felli2011,sherry2013,lignarolo2015} and in
simulations \citep{ivanell2010,sarmast2014,posa2021}, where it precedes the breakdown of the vortices and the
mixing of the wake. For the two interlaced helices of a two-bladed rotor, the pairing of neighbouring turns brings
the vortex of one blade towards that of the other \citep{quaranta2019}, which is exactly a loss of the
half-revolution symmetry; related modes exist when each blade sheds more than one vortex \citep{castillo2022}. The
instability grows from whatever disturbance is present, and differences between the blades advance it
\citep{abraham2023flow,abraham2023exp}. The wake of a hovering rotor is unstable in the same way
\citep{bhagwat2000}, and secondary vortices that form in it can reach the blades and radiate noise
\citep{won2026}. In high-resolution simulations of hover \citep{chaderjian2011} the wake loses its regular
structure more readily than experiments show \citep{hariharan2020}, so a simulated wake has to be checked for
symmetry before any asymmetry is attributed to a body placed in it.

Pairing is usually identified once it is under way: from the visible orbit and leapfrogging of the vortices, or
from the growth of the displacement of their cores in phase-averaged images \citep{felli2011,quaranta2015}. To
attribute the onset to a body, a measure is needed that is evaluated on instantaneous cuts, that responds to the
first small closing of one vortex on its neighbour, and that is not confused by the steady changes of the spacing
in a slowing, contracting wake. We introduce such measures here: the gap fraction, the relative position of a
vortex between its two neighbours, and the gap asymmetry, the difference of the gap fraction between the vortices
of the two blades, which is zero for a symmetric wake and grows as the vortices of one blade close on those of
the other (\S\,\ref{sec:vortex}).

Three questions are therefore open. Can a downstream body by itself set the subharmonic state of an otherwise
symmetric wake, and where does the pairing begin? How do alternating gaps between the vortices change the loading of the surface they meet? And which
parts of the surfaces produce the broadband sound? We address them with scale-resolving simulations of the
configuration of \citet{karimian2023}, with identical blades, and an acoustic analogy applied to the blade and plate
surfaces, and quantify the onset of pairing with the gap asymmetry. The answer to the first question is yes: with
the plate at $0.25D$ the gaps between successive vortices alternate in size on the side of the wake that has passed the plate, while in the isolated wake they do not
alternate down to greater depths, and the plate radiates the half-$\fbpf$ tone at a level close to the measured one. We follow the
tone upstream, from the sound to the wall pressure, to the vortex ends on the plate and to the wake, and then do
the same for the broadband part.

The configuration, the simulations and the analysis are described in \S\,\ref{sec:method}, together with a
comparison of the isolated rotor with the measurements. The tonal noise is treated in \S\,\ref{sec:tonal} and the
broadband noise in \S\,\ref{sec:broadband}. Conclusions are given in \S\,\ref{sec:conclusions}.

\section{Configuration and methods}\label{sec:method}

\subsection{Configuration and cases}\label{sec:config}

The rotor is the two-bladed APC 16$\times$5.5MR propeller of \citet{karimian2023}, with diameter $D = 0.406$\,m
(radius $R$) and chord $\cref = 26.7$\,mm at $0.75R$, in hover. The rotation speed is 3654\,r.p.m., so that the
shaft frequency is 60.9\,Hz and $\fbpf = 122$\,Hz. This value is read from the measured sound spectra, whose tones
lie at multiples of 121.8\,Hz; other entries of \citet{karimian2023} imply speeds between 3030 and 3910\,r.p.m.
The tip speed is $\Vtip = 77.8$\,m\,s$^{-1}$, the tip Mach number 0.23 and the Reynolds number based on $\cref$ and
the speed at $0.75R$ is $1.1\times10^5$. The hub is not modelled; each blade starts at a radius of 9.5\,mm.

\begin{figure}
\centering
\includegraphics[width=0.85\textwidth]{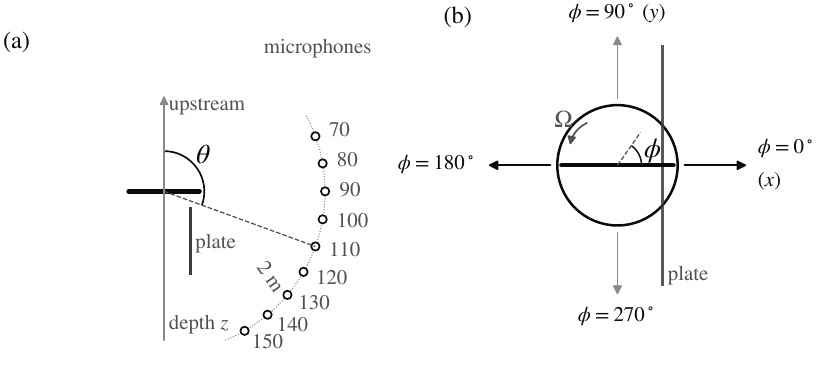}
\caption{Configuration and observers (not to scale). (\textit{a}) Side view in a meridional plane: rotor disc at
$z = 0$, wake towards increasing depth $z$, plate edge-on with its leading edge at $\zle/D = 0.10$ or $0.25$ and
its mid-plane at $x_p/R = 0.75$ or $0.70$; nine observers on an arc of radius 2\,m at polar angles
$\theta = 70^\circ$ to $150^\circ$ from the upstream axis. (\textit{b}) View from upstream: rotation sense, plate
span along $y$, and the azimuths $\phi$ of the observer planes; the planes $\phi = 0$ and $180^\circ$ contain the
plate normal and are used for the sound power.}
\label{fig:config}
\end{figure}

The plate has a chord of 0.259\,m, a thickness of 5\,mm and a span of 0.9\,m. It is parallel to the rotor axis,
with its chord along the axis and its leading edge facing the rotor (figure~\ref{fig:config}). Its edges are
described as sharp; we assume symmetric wedges 20\,mm long with an edge radius of 0.1\,mm. We use $z$ for the depth
below the rotor disc, $x$ for the direction from the axis towards the plate and $y$ along the span of the plate,
with the origin on the axis. The azimuth $\phi$ is measured from the $x$ axis in the direction of rotation, and
$\psi_1$ is the azimuth of blade 1. The plate is defined by the depth of its leading edge, $\zle$, and the position
of its mid-plane, $x_p$. The face of the plate turned towards the rotor axis is called the inboard face. Three cases
are computed (table~\ref{tab:cases}): the isolated rotor, the plate at $\zle/D = 0.10$ and $x_p/R = 0.75$, and the
plate at $\zle/D = 0.25$ and $x_p/R = 0.70$, as in the acoustic measurements. They are referred to below by
$z/D = 0.10$ and $z/D = 0.25$. In the isolated wake a tip vortex reaches the depth $0.10D$ at a wake age of about
$300^\circ$ and the depth $0.25D$ at about $545^\circ$, that is, after one and a half revolutions.

\begin{table}
\centering
\begin{tabular}{lccccc}
\toprule
Case & $\zle/D$ & $x_p/R$ & Wake age at the & Revolutions & Revolutions used \\
 & & & leading edge & sampled & for the spectra \\
\midrule
Isolated & -- & -- & -- & 13--16 & 14--16 \\
$z/D = 0.10$ & 0.10 & 0.75 & $300^\circ$ & 13--20 & 18--20 \\
$z/D = 0.25$ & 0.25 & 0.70 & $545^\circ$ & 13--27 & 21--23 \\
\bottomrule
\end{tabular}
\caption{Cases. Wake ages from the tip-vortex trajectory of the isolated rotor. Revolutions are counted from the
start of the simulation; the sampling begins with revolution 13 (\S\,\ref{sec:cfd}).}
\label{tab:cases}
\end{table}

\subsection{Flow simulation}\label{sec:cfd}

The compressible Navier--Stokes equations are solved with OVERFLOW 2.5.2 \citep{nichols2006} on overset structured
grids. The inviscid fluxes use the HLLE++ scheme \citep{tramel2009} with fifth-order reconstruction, and time is
advanced with an optimised second-order backward difference \citep{vatsa2010} and 20 sub-iterations per step.
Turbulence is modelled by delayed detached-eddy simulation \citep{spalart2006} based on the $k$--$\omega$ shear
stress transport model \citep{menter1994}, with a rotation correction. Attached boundary layers on the blades and
the plate are thus modelled, and the wake and its interaction with the plate are resolved.

\begin{figure}
\centering
\includegraphics[width=\textwidth]{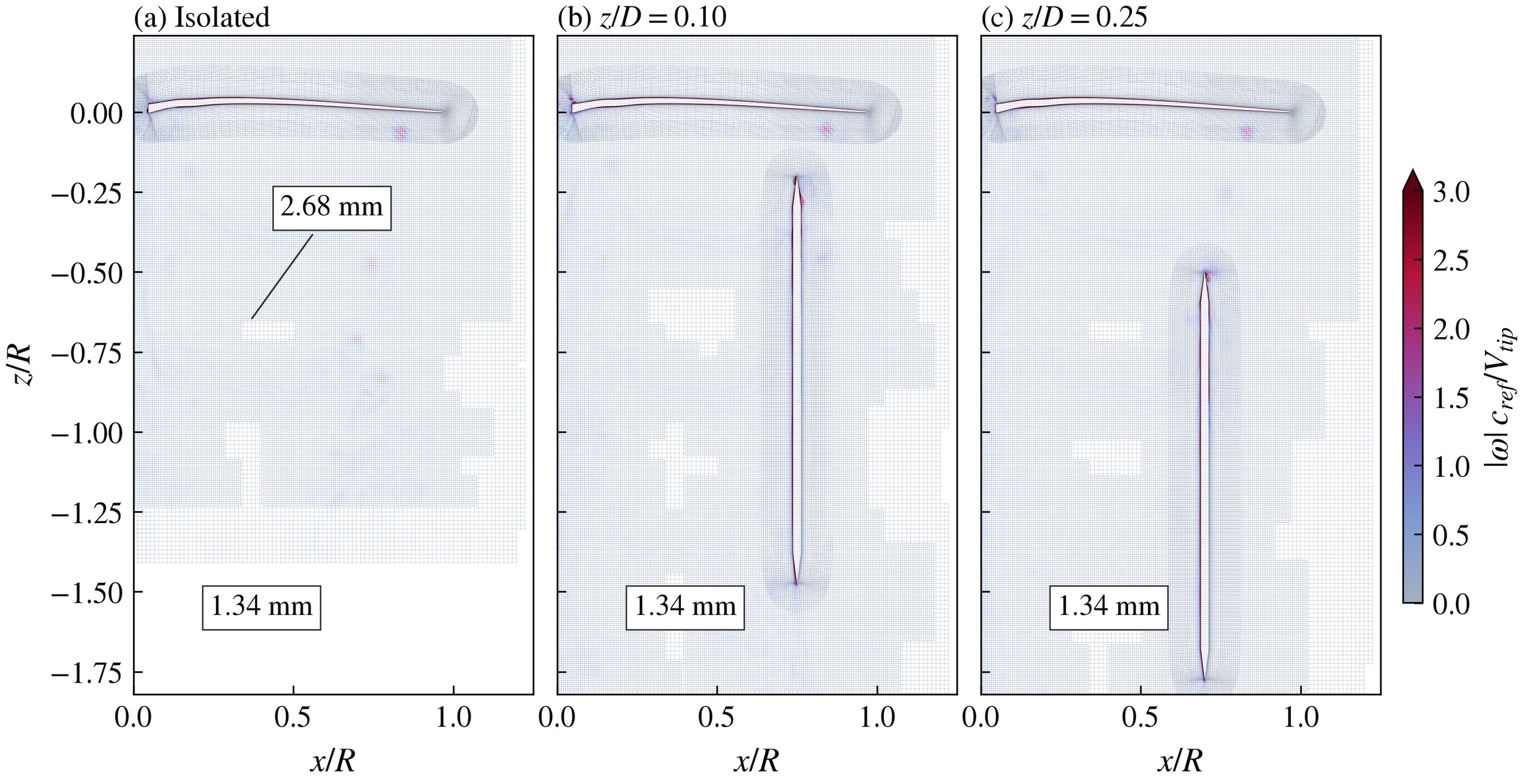}
\caption{Grid lines of all component grids in the plane $y = 0$, through blade 1 and the mid-span of the plate,
coloured by the magnitude of the vorticity $|\omega|\cref/\Vtip$: (\textit{a}) isolated rotor, (\textit{b})
$z/D = 0.10$, (\textit{c}) $z/D = 0.25$. The vertical axis is the height above the disc in radii. Off-body cells
finer than 2.7\,mm are drawn; the boxes give the cell size of the refined wake region and of the surrounding
grid.}
\label{fig:grid}
\end{figure}

Each blade is covered by a body-fitted grid of $277\times162\times54$ points with caps at the root and the tip, and
the plate by a grid of $365\times383\times45$ points with caps at its ends \citep{chan2002}. The first cell at the
wall is 3.7\,$\mu$m high on the blades and 13\,$\mu$m on the plate, for a wall distance of about one viscous unit.
The body-fitted grids hold 5.9 million points for the isolated rotor and 14.3 million with the plate. They are
embedded in Cartesian off-body grids that extend to $20R$. The off-body spacing is 1.34\,mm ($0.05\cref$) in a
region that contains the disc, the wake down to the plate and the forward part of the plate, so that a tip vortex
travels on cells of the same size from the blade to the plate (figure~\ref{fig:grid}). Elsewhere the spacing is
$0.10\cref$ or coarser and is refined to $0.05\cref$ where the solution requires it, every two time steps. A plate
case has about 64 million points in total. The connectivity between the grids is recomputed at every step, with no
orphan points at any step of any run. The plate surface grid has a spacing of $0.05\cref$ along the chord over the
first 60\,mm and $0.10\cref$ further aft, a difference that matters for the broadband results of
\S\,\ref{sec:broadband}. Appendix~\ref{app:numerics} gives an estimate
of the frequencies resolved by these grids.

Each case is started with ten revolutions at $2^\circ$ per step with the turbulence model in its
Reynolds-averaged form. The step is then reduced to $0.25^\circ$ (11.4\,$\mu$s, 1440 steps per revolution) and the
detached-eddy formulation is switched on. Two revolutions are discarded as a transient, and the sampling stage
follows: four revolutions for the isolated rotor, eight for $z/D = 0.10$ and fifteen for $z/D = 0.25$.
Revolutions are counted from the start of the simulation: the quick start takes revolutions 1--10, the transient
11 and 12, and the sampling begins with revolution 13. The surface pressure on the blades and the plate is
stored every $0.5^\circ$. Volume solutions are stored at twelve instants $30^\circ$ apart in revolution 21 of the
case $z/D = 0.25$, and at two instants for the isolated rotor.

\subsection{Sound and signal analysis}\label{sec:acoustics}

The far-field pressure is computed with Formulation 1 of Farassat for the Ffowcs Williams--Hawkings equation
\citep{ffowcs1969,farassat2007}, applied to the surfaces of the blades (thickness and loading) and of the plate
(loading), with the surface pressure only. The observers are those of the measurement: nine points on an arc of
radius 2\,m at polar angles $\theta = 70^\circ$ to $150^\circ$ from the upstream axis (figure~\ref{fig:config}).
The sound power is obtained as in \citet{karimian2023},
\begin{equation}
W = \sum_{\theta} \frac{\overline{p'^2}(\theta)}{\rho c}\, 2\pi r^2 \sin\theta\, \Delta\theta ,
\label{eq:pwl}
\end{equation}
with $r = 2$\,m and $\Delta\theta = 10^\circ$, and is averaged over the two planes that contain the plate normal,
$\phi = 0$ and $180^\circ$, because the side of the plate on which the microphones stood is not stated. Levels are
in decibels relative to 1\,pW. The measured spectra are taken from figure~28 of \citet{karimian2023}; they have one
value per 4.9\,Hz, and all spectra below are given per 4.9\,Hz bin.

\begin{figure}
\centering
\includegraphics[width=\textwidth]{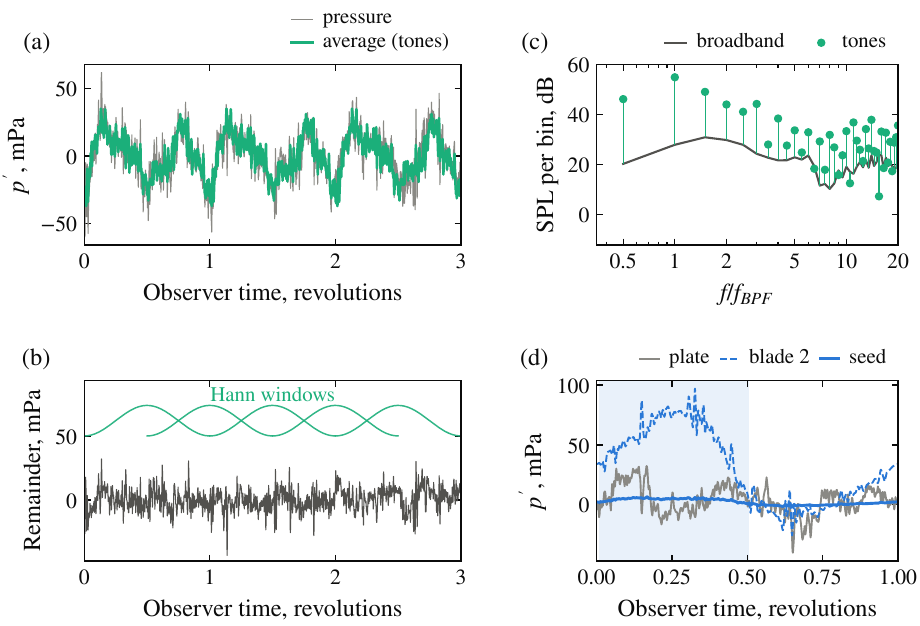}
\caption{Analysis of the far-field pressure, shown for one observer of the case $z/D = 0.25$ ($\phi = 0$,
$\theta = 110^\circ$). (\textit{a}) Pressure over revolutions 21--23 and its one-revolution average.
(\textit{b}) Remainder, with the five Hann windows of the spectral estimate. (\textit{c}) The two parts of the
spectrum: harmonics of the average (tones) and spectrum of the remainder (broadband). (\textit{d}) The blade seed:
averages of the plate signal and of the loading noise of blade 2, the half revolution of the plate signal assigned
to blade 2 (shaded), and the signal that is added to the pressure.}
\label{fig:analysis}
\end{figure}

The spectra are computed from three revolutions of each case (table~\ref{tab:cases} and
appendix~\ref{app:acoustics}): the last three of the isolated rotor and of $z/D = 0.10$, and revolutions 21--23 at
$z/D = 0.25$, before the flow changes to its mirror image in revolution 25 (\S\,\ref{sec:steady}). The signal
is split as shown in figure~\ref{fig:analysis}. The average of the three revolutions, a function of the rotor
position, contains the tones: its Fourier coefficients give the level at each multiple of the shaft frequency. The
remainder is the broadband part. Its power spectral density is estimated by Welch's method \citep{welch1967} with
one-revolution Hann windows and 50\,\% overlap, which gives five segments, and is multiplied by 4.9\,Hz. No
correction is applied to either part. The 90\,\% interval of the broadband estimate, from the chi-square
distribution with the equivalent number of degrees of freedom \citep{bendat2010}, is $-2.7$ to $+4.2$\dB{} per bin;
it assumes a stationary signal. No interval is given for the tones. With one-revolution windows the estimate
exists at multiples of the shaft frequency only, and lines drawn between these points are interpolations.

The simulations model the attached boundary layers of the blades and of the plate and therefore contain no
trailing-edge noise. This part is computed separately with a trailing-edge noise model
(\S\,\ref{sec:tenoise}). The result is added to the broadband part as a sound power.

The blades of the simulation are identical; those of the experiment are not, since the measured isolated rotor
has a half-$\fbpf$ tone of 54\dB{}. To show what a difference between the blades does to each spectrum, one blade
is made stronger by a fraction $\delta_b$: the loading noise of blade 2, and the part of the plate signal in
the half revolution associated with the passage of its vortex, are multiplied by $1 + \delta_b$
(figure~\ref{fig:analysis}\textit{d}). One value, $\delta_b = 0.07$, is used for the three cases. It
reproduces the measured half-$\fbpf$ tone of the isolated rotor and corresponds to about $0.5^\circ$ of blade pitch.
This seed is a linear superposition on the computed sound, not a simulation with different blades. Spectra are
shown with and without it, and with the other blade made stronger instead.

\subsection{Trailing-edge noise model}\label{sec:tenoise}

The trailing-edge noise of the blades and of the plate is computed with UCD-QuietFly \citep{li2020,li2021},
following the coupling with a flow simulation described by \citet{brown2025} for a wing in a propeller slipstream.
Each blade and the plate are divided into spanwise strips of width $\Delta y$ and local chord $c$. The program
is used in its version 3.3, which corrects the kinematics of the equations printed in \citet{li2020,li2021}. For a
blade strip at the radius $r$ and the azimuth $\psi$, the spectrum of the far-field pressure emitted at the
frequency $\omega$ in the frame of the strip is
\begin{equation}
\bar S_{pp}(\omega) = \frac{s_c}{32\pi^{2}} \left(\frac{\omega c Z}{c_0\,\varepsilon_r^{2}}\right)^{2}
\Delta y\,|\mathcal{L}(\omega)|^{2}\, l_{y}(\omega)\, \Phi_{pp}(\omega), \qquad
\varepsilon_r = R_s + M_r X_r,
\label{eq:amiet}
\end{equation}
where $c_0$ is the speed of sound, $M_r = \Omega r/c_0$, $R_s$ the distance from the strip to the observer at the
time of emission, $X_r$ the coordinate of the observer in the plane of the rotor, opposite to the direction of
rotation, and $Z$ its coordinate normal to the chord. $\mathcal{L}$ is the transfer function of \citet{amiet1976}
in the form of \citet{roger2005}, with their leading-edge back-scattering term, $l_{y}$ the spanwise correlation
length of the wall pressure and $\Phi_{pp}$ its spectrum near the trailing edge. The factor $s_c = 4$ is the
correction of \citet{moreau2009}, which gives levels 6\dB{} above those of Amiet's model ($s_c = 1$). The
observer receives the frequency $\omega_d$, with $\omega/\omega_d = 1 + M_r X_r/R_s$ for the hovering rotor, and
the spectrum at the observer is the average over the azimuth at fixed $\omega_d$,
\begin{equation}
S_{pp}(\omega_d) = \frac{1}{2\pi}\int_0^{2\pi} \left(\frac{\omega}{\omega_d}\right)^{2} \bar S_{pp}(\omega)\,
\mathrm{d}\psi,
\label{eq:amietavg}
\end{equation}
summed over the strips, the two surfaces and the blades. One factor $\omega/\omega_d$ comes from the frequency
shift and the other from the time during which the observer receives the sound of each azimuth. The plate does
not move, so $M_r = 0$, $\omega = \omega_d$ and $\varepsilon_r = R_s$ for its strips, and the average is taken over
the azimuth of the rotor, on which the flow at the plate depends. The simulation does not resolve the turbulence of the
attached boundary layers, so $\Phi_{pp}$ is taken from the model of \citet{lee2018}, which depends on the velocity at
the edge of the boundary layer, the skin friction, the chordwise pressure gradient and the displacement and
momentum thicknesses, and which has been tested for zero, favourable and adverse pressure gradients
\citep{lee2019}.

\begin{figure}
\centering
\includegraphics[width=0.9\textwidth]{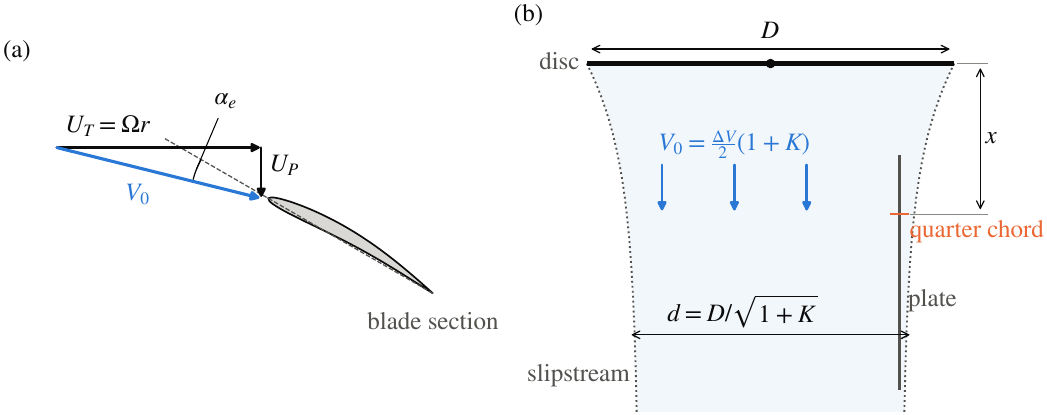}
\caption{Inputs of the trailing-edge noise model. (\textit{a}) Blade section: in-plane velocity $U_T = \Omega r$,
normal velocity $U_P$, effective velocity $V_0$ and effective angle of attack $\alpha_e$. (\textit{b}) Side view
for $z/D = 0.25$, to scale: rotor disc, slipstream boundary of momentum theory, and the plate edge-on at $0.70R$;
the velocity $V_0$ is evaluated at the distance $x$ of the quarter chord from the disc.}
\label{fig:tenoise}
\end{figure}

The boundary-layer quantities are not taken from the three-dimensional solution, which is less reliable for this
purpose than a sectional approach \citep{won2025,jung2023}. Each strip is treated as a two-dimensional section
with an effective velocity $V_0$ and an effective angle of attack $\alpha_e$
(figure~\ref{fig:tenoise}\textit{a}), and its boundary layer is computed with XFOIL \citep{drela1989}. The angle
$\alpha_e$ is the one at which the section carries the load of the simulation: with the normal and chordwise
force coefficients $C_n$ and $C_c$ of the section,
\begin{equation}
C_l = C_n\cos\alpha_e + C_c\sin\alpha_e, \qquad C_l = C_{l_\alpha}\alpha_e + C_{l_0},
\label{eq:alphae}
\end{equation}
solved by iteration, where $C_{l_\alpha}$ and $C_{l_0}$ are the lift-curve slope and the lift coefficient at zero
angle of attack of the section. This is a quasi-steady approach: the boundary layer at each azimuth is that of a
steady flow at the instantaneous $\alpha_e$.

For the blades the induced velocity is small compared with the rotational velocity over the outer sections, which
dominate the noise, so $V_0 = \Omega r$. Forty strips between $0.15R$ and the tip are used, with the tapered chord
of the blade; $C_n$ and $C_c$ are the time averages of the simulation, and $C_{l_\alpha}$ and $C_{l_0}$ come from
XFOIL polars of five sections of the blade at the local Reynolds and Mach numbers.

The plate has no free stream of its own. Its velocity is that of the contracting slipstream of momentum theory
\citep{kuhn1956}, which for a rotor in hover of thrust $T$ and disc area $A$ gives, at a distance $x$ below the disc,
\begin{equation}
V_0 = \frac{\Delta V}{2}\,(1 + K), \qquad \Delta V = \sqrt{\frac{2T}{\rho A}}, \qquad
K = \frac{x/D}{\sqrt{1/4 + (x/D)^{2}}},
\label{eq:slipstream}
\end{equation}
and a slipstream diameter $d = D/\sqrt{1+K}$ (figure~\ref{fig:tenoise}\textit{b}). With $x$ taken at the quarter
chord of the plate, $V_0$ is 7.7\,m\,s$^{-1}$ for $z/D = 0.10$ and 8.6\,m\,s$^{-1}$ for $z/D = 0.25$. Only the
part of the span inside the slipstream is computed, in 14 strips. The effective angle of attack varies with the
span station and with the azimuth of the rotor: it follows from (\ref{eq:alphae}) with the normal force per unit
span of the simulation (mean and first 16 shaft harmonics of the wall pressure), $C_c = 0$, $C_{l_0} = 0$ and
$C_{l_\alpha} = 2\pi$, at 24 azimuths, and is limited to $\pm15^\circ$. The unsteadiness of the wake thus enters
through $\alpha_e$, while $V_0$ is constant.

\subsection{Vortex identification}\label{sec:vortex}

\begin{figure}
\centering
\includegraphics[width=\textwidth]{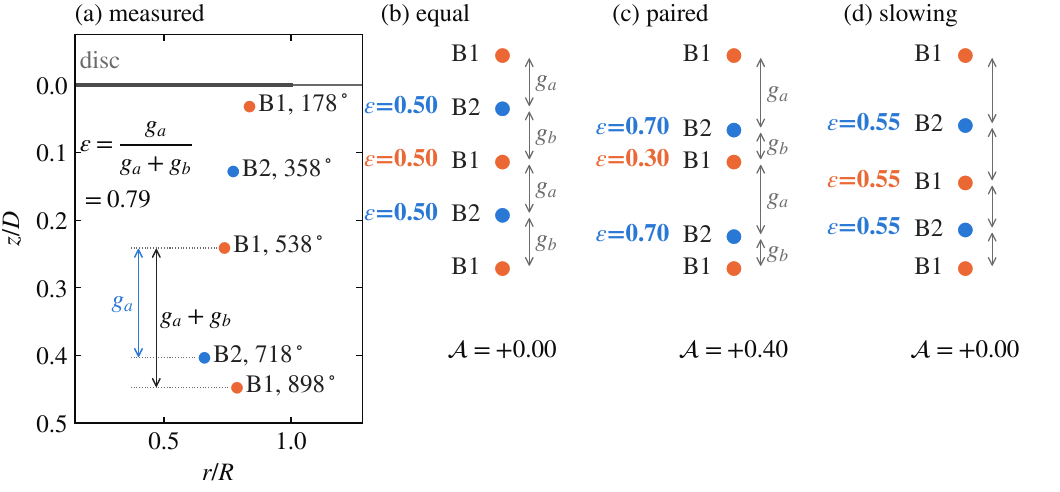}\\[6pt]
\includegraphics[width=\textwidth]{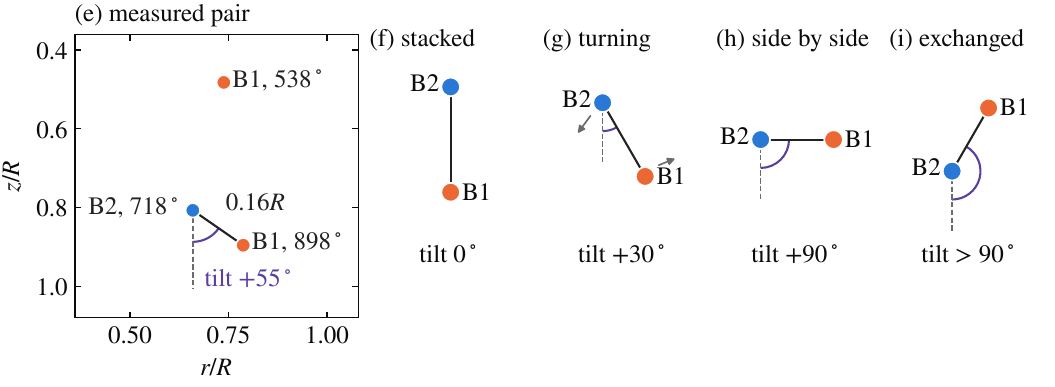}
\caption{Measures of the vortex spacing; blade-1 cores orange (B1), blade-2 cores blue (B2). (\textit{a})
Tip-vortex cores in one meridional half-plane of the case $z/D = 0.25$ ($\phi = 180^\circ$), labelled with blade
and wake age. The gap $g_a$ above a blade-2 core and the sum $g_a + g_b$ give its gap fraction $\varepsilon$
of~(\ref{eq:eps}). (\textit{b}) Equal gaps: $\varepsilon = 0.5$ for every core and $\gasym = 0$. (\textit{c})
Paired: the blade-2 cores are displaced towards the blade-1 cores below them, $\gasym > 0$. (\textit{d}) Gaps
that shrink with depth by a constant ratio, as in a slowing wake: the spacing is not even, but it does not
alternate; every core has the same $\varepsilon \neq 0.5$ and $\gasym = 0$. The numbers beside the cores are their gap fractions. (\textit{e}) A measured pair with its
separation and tilt. (\textit{f}--\textit{i}) Stages of the orbit of two co-rotating vortices: stacked, turning,
side by side, exchanged.}
\label{fig:defs}
\end{figure}

In each stored volume solution the tip vortices are located in 72 meridional half-planes, $5^\circ$ apart, as
extrema of the azimuthal vorticity. A fit of helical filaments through the cores gives the wake age of each core
and the blade that shed it. To quantify the onset of pairing we introduce two measures of the spacing,
evaluated on every instantaneous half-plane. The first is the position of each core between its two neighbours. For a core at depth $z$ with its neighbours at depths $z_{\uparrow}$
above and $z_{\downarrow}$ below, the gap fraction is
\begin{equation}
\varepsilon = \frac{z - z_{\uparrow}}{z_{\downarrow} - z_{\uparrow}} ,
\label{eq:eps}
\end{equation}
which is 0.5 for a core midway between its neighbours (figure~\ref{fig:defs}\textit{a}). Let $g_a$ be the gap
above a blade-2 core and $g_b$ the gap below it. If the gaps alternate strictly, the blade-2 cores have
$\varepsilon_{B2} = g_a/(g_a + g_b)$ and the blade-1 cores $\varepsilon_{B1} = g_b/(g_a + g_b)$, and their
difference, the gap asymmetry, is
\begin{equation}
\gasym = \varepsilon_{B2} - \varepsilon_{B1} = \frac{g_a - g_b}{g_a + g_b} .
\label{eq:asym}
\end{equation}
It is positive when the blade-2 vortices have moved towards the blade-1 vortices below them, so that the gaps
alternate between a short and a long one (figure~\ref{fig:defs}\textit{c}), and zero when the gaps do not
alternate. The gaps need not be equal for that: in the wake they also shrink with depth, because the descent of
the vortices slows, and the spacing is then not even, but it is the same for both blades. The quantity of
interest here is the alternation, not the spacing itself. Such a change gives the cores of
both blades the same gap fraction, different from 0.5 (figure~\ref{fig:defs}\textit{d}), exactly if successive
gaps are in a constant ratio and to leading order otherwise. We therefore evaluate $\gasym$ as the difference
between the median gap fractions of the blade-2 and the blade-1 cores in the same range of depth or wake age,
which removes the smooth change and keeps the alternation. A pair of
neighbouring cores is further described by its separation and by its tilt, the angle of the line joining the
cores from the axial direction, positive when the lower core lies at a larger radius than the upper one. These quantities are
computed from all cores of the twelve instants together. Their spread is given by the values of the single
instants, each computed from the cores of that instant only. Cores of one instant in neighbouring half-planes lie on
the same few vortices and are not independent measurements, so they are not used to estimate an uncertainty.
The twelve instants belong to one revolution: their spread shows the variation within a revolution, not between
revolutions.

On the plate, the footprint of a vortex is followed as a minimum of the wall pressure, and the vortex ends are
located as patches of wall-normal vorticity on the grid surfaces 5 and 10\,mm from the wall. The lean of a vortex
end is the chordwise distance between its positions on these two surfaces.

\subsection{Isolated rotor and comparison with the measurements}\label{sec:validation}

The computed thrust of the isolated rotor is 8.9\,N, with a thrust coefficient $T/\rho n^2D^4 = 0.072$ against
0.071 measured (table~\ref{tab:loads}). The plate changes the mean thrust by less than 0.3\,\%.

\begin{table}
\centering
\begin{tabular}{lcccc}
\toprule
Case & Thrust, N & Torque, N\,m & $C_T$ & Figure of merit \\
\midrule
Isolated & 8.88 & 0.173 & 0.0716 & 0.71 \\
$z/D = 0.10$ & 8.85 & 0.173 & 0.0714 & 0.71 \\
$z/D = 0.25$ & 8.86 & 0.173 & 0.0715 & 0.71 \\
Measured, isolated & -- & -- & 0.0706 & -- \\
\bottomrule
\end{tabular}
\caption{Mean loads of the rotor. $C_T = T/\rho n^2 D^4$ with $n$ the rotation rate; measured value from
\citet{karimian2023}.}
\label{tab:loads}
\end{table}

\begin{figure}
\centering
\includegraphics[width=0.5\textwidth]{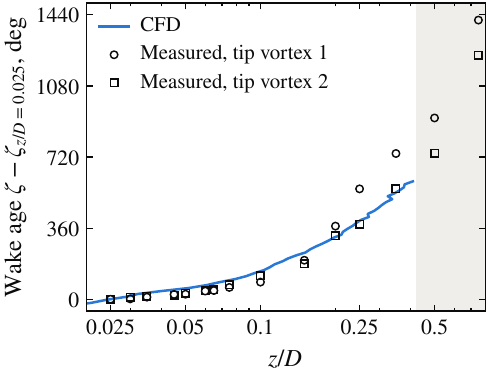}
\caption{Isolated rotor: wake age of the tip vortex relative to its value at $z/D = 0.025$, against depth:
simulation (line) and the two vortices measured by \citet{karimian2023} (symbols); shading: the computed wake has
broken up.}
\label{fig:validation}
\end{figure}

The wake is compared with the hot-wire data of \citet{karimian2023} in figure~\ref{fig:validation}. The wake age
as a function of depth agrees with both measured vortices down to $z/D = 0.35$: the computed vortex is at
$z/D = 0.036$, 0.13, 0.25 and 0.38 after 180, 360, 540 and $720^\circ$. Since the plate positions are set by depth
and the onset of pairing is discussed in terms of wake age, this is the relation the rest of the paper relies on.

Three uncertainties of the comparison with the experiment should be kept in mind: the rotation speed, for which the
source is not consistent, and which may have been about 8\,\% higher for the measurement of the isolated rotor than
for the plate cases; the shape of the plate edges, which is assumed; and the hub, which is absent from the model.

\section{Tonal noise}\label{sec:tonal}

\subsection{Flow and spectra}\label{sec:spectra}

\begin{figure}
\centering
\includegraphics[width=\textwidth]{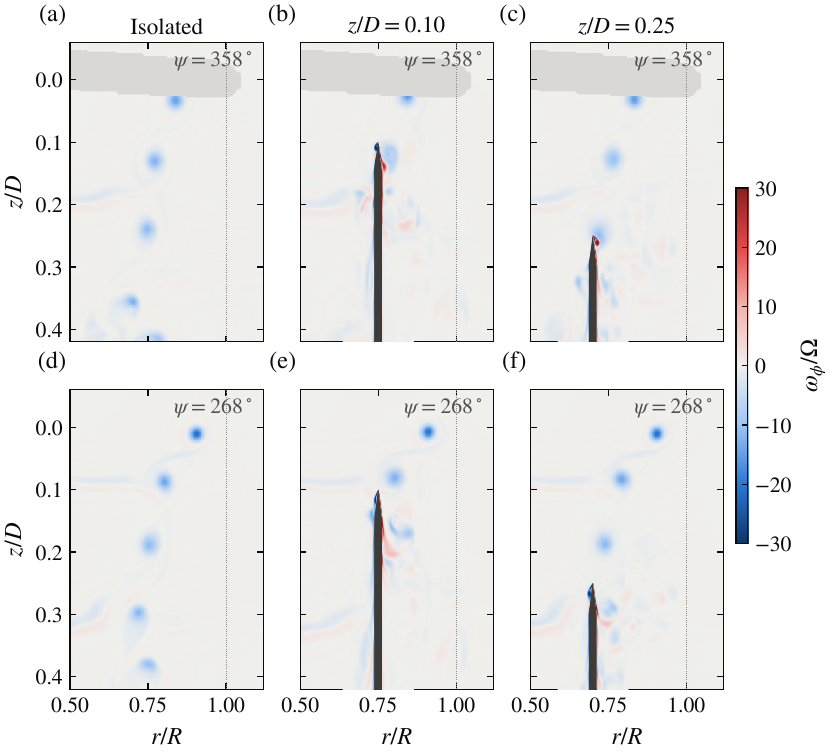}
\caption{Azimuthal vorticity $\omega_\phi/\Omega$ in the meridional half-plane through the mid-span of the plate
($\phi = 0$): (\textit{a},\textit{d}) isolated rotor, (\textit{b},\textit{e}) $z/D = 0.10$, (\textit{c},\textit{f})
$z/D = 0.25$, at $\psi_1 = 358^\circ$ (top) and $268^\circ$ (bottom). Dark strip: plate. Grey: no off-body data
near blade 1.}
\label{fig:flow}
\end{figure}

Figure~\ref{fig:flow} shows what the plate meets at the two positions. In the isolated wake the cores descend and
contract in a regular sequence. At $z/D = 0.10$ the plate cuts each vortex about $300^\circ$ after it was shed; the
vortex wraps around the leading edge and vorticity of the opposite sign appears on the faces. At $z/D = 0.25$ the
vortex arrives after one and a half revolutions, and the wake below the leading edge is less regular. Upstream of
the plates the vortices look the same as in the isolated wake.

\begin{figure}
\centering
\includegraphics[width=\textwidth]{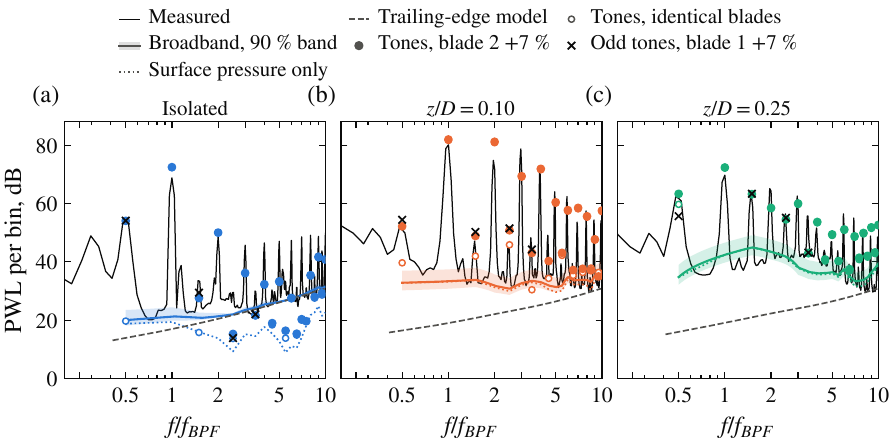}
\caption{Sound power level per 4.9\,Hz bin, predicted and measured \citep{karimian2023}: (\textit{a}) isolated
rotor, (\textit{b}) $z/D = 0.10$, (\textit{c}) $z/D = 0.25$. Open circles: tones with identical blades. Filled
circles: tones with blade 2 stronger by 7\,\%. Crosses: odd shaft harmonics with blade 1 stronger instead. Solid
line and band: broadband part, the sum of the surface-pressure contribution (dotted) and the trailing-edge noise
model (dashed), with the 90\,\% interval of the former. Revolutions 14--16, 18--20 and
21--23.}
\label{fig:spectra}
\end{figure}

The sound power spectra are compared with the measurement in figure~\ref{fig:spectra}, and the levels of the first
tones are listed in table~\ref{tab:tones}. The blade-passing tone is predicted within 3.5\dB{} in the three cases,
on the high side. The plate at $z/D = 0.10$ raises it by 9\dB{} (11\dB{} measured), and the plate at $z/D = 0.25$
leaves it unchanged (measured: $+1$\dB{}). At $z/D = 0.10$ the second to fourth harmonics differ from the measurement by $+6$, $-10$ and $+1$\dB{}. For
the isolated rotor the harmonics above the second are 10--15\dB{} below the measured ones, which stay near 46\dB{}
up to the sixth harmonic instead of decaying. We attribute this to a source in the facility that is absent from the
simulation, such as inflow distortion or the rotor support. It would be present in all three measurements, but with
the plate the predicted harmonics are 50--80\dB{} and mask it; it reappears where they are weakest (the fifth and
sixth harmonics, 4--6\dB{} above the prediction).

\begin{table}
\centering
\begin{tabular}{lcccccc}
\toprule
 & \multicolumn{2}{c}{Isolated} & \multicolumn{2}{c}{$z/D = 0.10$} & \multicolumn{2}{c}{$z/D = 0.25$} \\
$f/\fbpf$ & Predicted & Measured & Predicted & Measured & Predicted & Measured \\
\midrule
0.5 & 19.7 (54.0) & 54.3 & 39.7 (52.2) & 51.9 & 59.7 (63.3) & 62.6 \\
1   & 72.3 & 68.8 & 81.6 & 80.1 & 72.2 & 69.7 \\
1.5 & 15.8 (27.6) & 33.5 & 41.9 (48.9) & 47.1 & 63.0 (63.2) & 63.8 \\
2   & 49.9 & 48.5 & 80.9 & 74.8 & 58.3 & 65.1 \\
3   & 35.9 & 45.7 & 69.1 & 78.7 & 59.7 & 62.6 \\
4   & 32.0 & 46.5 & 71.6 & 70.4 & 53.4 & 51.6 \\
\bottomrule
\end{tabular}
\caption{Tone sound power levels, dB re 1\,pW. Predicted: identical blades; in parentheses, with blade 2 stronger
by 7\,\% (odd shaft harmonics only; the even ones change by less than 0.5\dB{}). Measured: peaks of the spectra of
\citet{karimian2023}.}
\label{tab:tones}
\end{table}

\begin{figure}
\centering
\includegraphics[width=\textwidth]{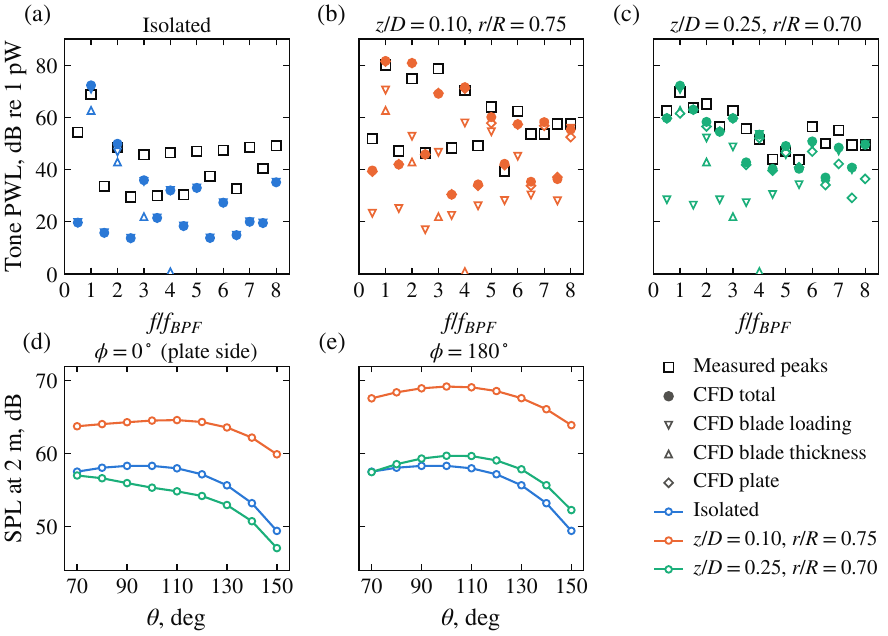}
\caption{(\textit{a}--\textit{c}) Tone sound power at the shaft harmonics by source, identical blades: total, blade
loading, blade thickness and plate, with the measured peaks. (\textit{d},\textit{e}) Sound pressure level of the
blade-passing tone at 2\,m against the polar angle, in the plane $\phi = 0$ on the plate side and in the opposite
plane. Revolutions as in table~\ref{tab:cases}.}
\label{fig:tones}
\end{figure}

The result of interest is at the odd multiples of the shaft frequency. With identical blades the isolated rotor
and the case $z/D = 0.10$ have no tone there: 20 and 40\dB{} at $\fbpf/2$, against 54 and 52\dB{} measured. These measured tones come from a difference
between the blades of the experiment: with one blade 7\,\% stronger (\S\,\ref{sec:acoustics}) the prediction gives 54
and 52\dB{} (table~\ref{tab:tones}), without any alternation of the vortex gaps (\S\,\ref{sec:steady}). The
case $z/D = 0.25$ has one, 60\dB{} against 63\dB{} measured, and another at $1.5\fbpf$, 63\dB{} against 64\dB{}.
Figure~\ref{fig:tones}(\textit{a}--\textit{c}) separates the sources. The half-$\fbpf$ tone at $z/D = 0.25$ is
radiated by the plate; the blade loading contributes 28\dB{}. The blade-passing tone of that case still comes from
the blades (71\dB{}; plate 62\dB{}). At $z/D = 0.10$ the plate radiates every harmonic of $\fbpf$, the first
included (81\dB{}, against 71\dB{} from the blades). In the plane of the plate normal the two contributions
interfere: at $z/D = 0.10$ the blade-passing tone is 4--5\dB{} louder on the side away from the plate, and at
$z/D = 0.25$ it is up to 3\dB{} below that of the isolated rotor on the plate side and up to 3\dB{} above it on the other
(figure~\ref{fig:tones}\textit{d},\textit{e}).

So the simulation with identical blades contains a tone at the shaft frequency for one plate position and not for
the other, and the plate radiates it. The plate force confirms this without any acoustics: the ratio of the odd to
the even shaft harmonics of the force normal to the plate is 0.02--0.07 in every revolution at $z/D = 0.10$ and
0.9--1.9 in revolutions 17--23 at $z/D = 0.25$ (\S\,\ref{sec:steady}). The next question is where on the plate
the load at the shaft frequency acts.

\subsection{The source on the plate: one footprint per revolution}\label{sec:source}

\begin{figure}
\centering
\includegraphics[width=\textwidth]{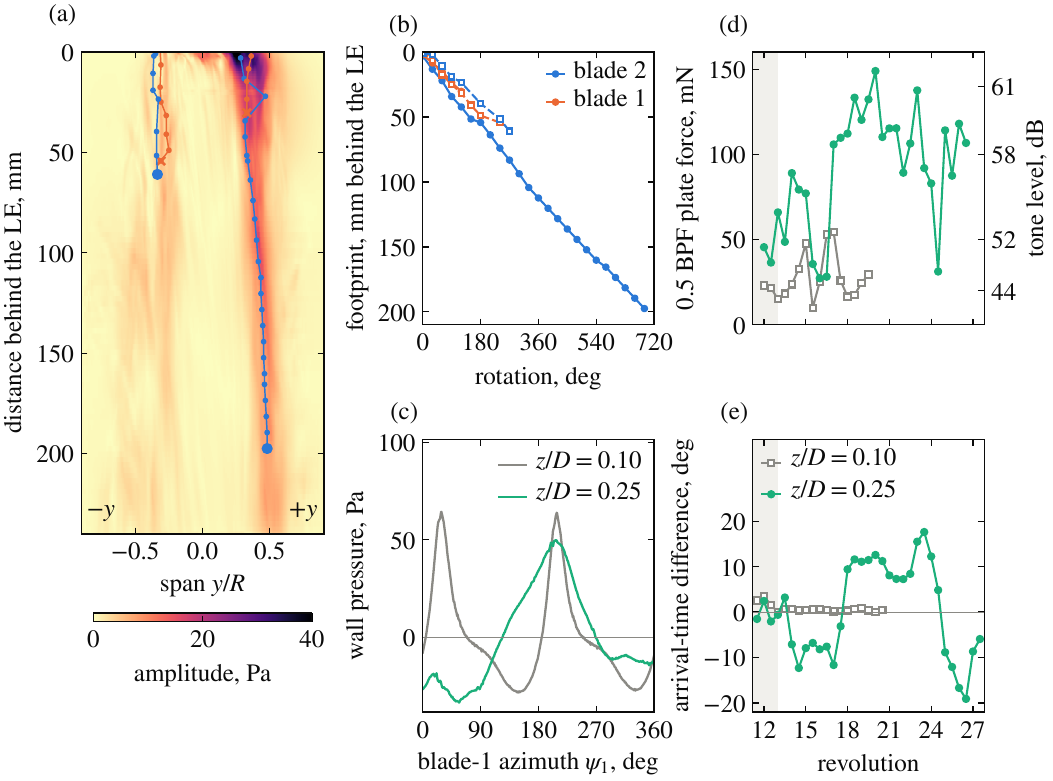}
\caption{Source of the half-$\fbpf$ tone, $z/D = 0.25$. (\textit{a}) Amplitude of the wall pressure at the shaft
frequency on the inboard face (revolutions 17--20), with the paths of the footprints of the blade-1 and blade-2
vortices (revolution 21). (\textit{b}) Chordwise position of the footprints against rotation since their arrival at
the leading edge, side $y > 0$ (solid) and $y < 0$ (dashed). (\textit{c}) Wall pressure on the path at $y/R = 0.4$,
5\,mm behind the leading edge, averaged over revolutions 18--20, for both plate cases. (\textit{d}) Amplitude of the
plate force at the shaft frequency in two-revolution windows; right-hand scale: sound power level of the
equivalent compact dipole in the planes of the plate normal, (\ref{eq:dipole}). Shading in (\textit{d},\textit{e}): transient, revolutions 11 and 12. (\textit{e}) Arrival-time difference at the leading edge: how late the blade-1 vortex arrives compared with even spacing, i.e. compared with the instant halfway between the blade-2 arrivals before and after it, in degrees of rotation (positive: blade 1 late; zero for evenly spaced vortices).}
\label{fig:tone_source}
\end{figure}

The amplitude of the wall pressure at the shaft frequency is concentrated in a streak on the inboard face, on the
side $y > 0$, between $y/R = 0.3$ and 0.5 (figure~\ref{fig:tone_source}\textit{a}). The streak follows the path of
the footprint of the blade-2 vortex, which can be traced over 200\,mm of the chord. The footprint of the blade-1
vortex on that side is lost 30\,mm behind the leading edge. On the side $y < 0$ both footprints reach 55--60\,mm
(figure~\ref{fig:tone_source}\textit{b}). The path on the side $y > 0$ therefore carries one footprint per
revolution, and the wall pressure on it has one cycle per revolution, against two equal cycles at $z/D = 0.10$
(figure~\ref{fig:tone_source}\textit{c}). The wall pressure sampled every $0.5^\circ$ shows the loss directly: the
suction of the blade-1 footprint halves within about $40^\circ$ of rotation as the blade-2 vortex arrives at the
leading edge.

The net force normal to the plate at the shaft frequency, $\hat F$, settles in revolution 17, when the
arrival-time difference at the leading edge (the delay of the blade-1 vortex relative to even spacing) settles at 9--$14^\circ$ of rotation; it stays positive until revolution 24
(figure~\ref{fig:tone_source}\textit{d},\textit{e}). Its amplitude is 0.10--0.14\,N in revolutions 17--22. The acoustic wavelength
at 61\,Hz is 5.6\,m, much larger than the plate, so the plate radiates as a compact dipole \citep{curle1955}. In a
plane that contains the plate normal, the sound power of such a dipole over the observer arc
of~(\ref{eq:pwl}) is
\begin{equation}
W = \frac{\omega^2 \hat F^2}{16\pi \rho c^3} \sum_\theta \sin^3\theta\, \Delta\theta ,
\label{eq:dipole}
\end{equation}
with $\omega$ the angular frequency and the sum equal to 1.06 for the nine observers. A force of 0.12\,N gives
60\dB{}, the level that the surface integration gives for the plate. The tone is thus the sound of this force.
At $z/D = 0.10$ the same component of the force is 10--55\,mN with a phase that wanders from one revolution to the
next, and there is no tone.

In revolutions 14--16 the arrival-time difference was of similar size and of opposite sign, without a steady force at
the shaft frequency (figure~\ref{fig:tone_source}\textit{d},\textit{e}). An arrival-time difference is therefore necessary but not sufficient: the tone appears only once the
uneven arrival also costs one vortex its footprint, so that the loading along the chord adds up in phase.
Section~\ref{sec:wake} shows where the uneven arrival comes from, and \S\,\ref{sec:bend} how it costs the blade-1
vortex its footprint.

\subsection{The wake: alternating gaps set by the plate}\label{sec:wake}

\begin{figure}
\centering
\includegraphics[width=\textwidth]{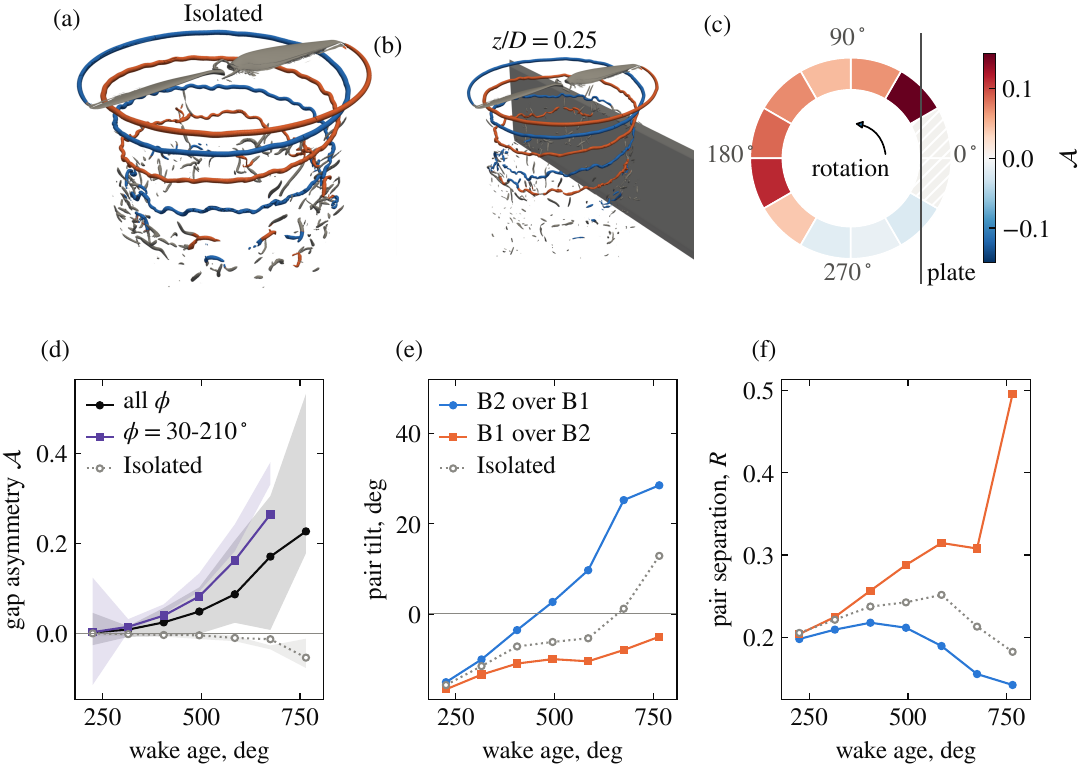}
\caption{Spacing of the tip vortices. (\textit{a},\textit{b}) Tip vortices (isosurface of the $Q$ criterion,
coloured by blade) at $\psi_1 = 358^\circ$: isolated rotor and $z/D = 0.25$. (\textit{c}) View from upstream of the
gap asymmetry $\gasym$ at the depth of the leading edge, $z/D = 0.20$--0.25, in $30^\circ$ sectors; the plate is at $x = 0.70R$; hatched sectors:
vortices cut by the plate. (\textit{d}) Gap asymmetry against wake age, from all cores and from the sector
$\phi = 30$--$210^\circ$ past the plate; shaded: range of the values of the single instants.
(\textit{e}) Tilt from the vertical and (\textit{f}) separation of the vortex pairs against the wake age of the upper core;
$z/D = 0.25$: pairs at $\phi = 0$--$225^\circ$, by the blade of the upper core. Case $z/D = 0.25$: twelve
instants of revolution 21; isolated rotor: two instants.}
\label{fig:wake}
\end{figure}

In the isolated wake the gap asymmetry $\gasym$ of~(\ref{eq:asym}) stays
at $-0.02$ down to $z/D \approx 0.33$ ($-0.02$ and $-0.01$ at the two instants): the gaps between the two
vortices do not alternate over the range of depths of both plates (figure~\ref{fig:wake}\textit{a},\textit{d}).

With the plate at $z/D = 0.25$ the asymmetry is zero up to a wake age of about $450^\circ$ and then grows
(figure~\ref{fig:wake}\textit{d}). Where the noise is made, at the depth of the leading edge
($z/D = 0.20$--0.25, wake age about $510^\circ$), it is 0.06 over all azimuths and positive at each of the twelve
instants (0.00 to 0.12); in the isolated wake it is 0.00 at this depth ($-0.01$ and $-0.00$ at the two instants).
A value of 0.06 means that the gaps on the two sides of a core differ by about 12\,\%. The asymmetry is organised in
the laboratory frame (figure~\ref{fig:wake}\textit{c}): 0.09 in the sector $\phi = 30$--$210^\circ$, which the
vortices enter after passing the plate (0.12 to 0.14 at the four instants that hold cores of both blades there; the
value from all cores also includes instants with cores of one blade only), and $-0.01$ in the sector
$\phi = 240$--$330^\circ$, where they approach it. This alternation sets the timing at the plate: a gap
asymmetry $\gasym$ delays the blade-1 vortex by about $180^\circ\gasym$, here 11--$16^\circ$, against the
9--$14^\circ$ measured at the leading edge (figure~\ref{fig:tone_source}\textit{e}). Alongside the plate the alternation keeps growing: at
$z/D = 0.30$--0.45 the asymmetry is 0.16 over all azimuths (0.03 to 0.19, positive at all twelve instants) and
0.25 past the plate (0.20 to 0.42 at seven instants). Below $z/D \approx 0.35$ only three to six instants hold
cores of both blades, so these deeper values rest on the fewest measurements. The younger blade-2 vortex closes on the older blade-1
vortex below it. The pairs so formed turn from $-4^\circ$ to $+29^\circ$ while their separation falls from $0.22R$
to $0.14R$ (figure~\ref{fig:wake}\textit{e},\textit{f}): the upper vortex moves inwards and down and the lower
one outwards. This is the first part of the orbit of two co-rotating vortices
(figure~\ref{fig:defs}\textit{f}--\textit{i}). No pair is seen to pass $90^\circ$, so the vortices do not exchange
positions before they cease to be identifiable. We call this the onset of pairing. The order of arrival at the
plate remains blade 1, blade 2, blade 1; only the gaps differ.

The alternation of the gaps is therefore not a property of the free wake at these depths in the simulation. It appears with
the plate, on the side of the wake that has passed the plate, and it sets in at $z/D \approx 0.2$, just above the
leading edge. The isolated wake begins to pair as well, but later. Its pairs start to rotate (tilt crossing
zero) at a wake age of about $670^\circ$ against $470^\circ$ with the plate, and their separation starts to fall
after about $590^\circ$ against $400^\circ$ (figure~\ref{fig:wake}\textit{e},\textit{f}); its gap asymmetry
departs from zero only beyond $720^\circ$, and with the opposite sign ($-0.05$). Interlaced helical vortices are
unstable and pair without any body \citep{quaranta2019}; the plate brings the onset forward by about $200^\circ$ of
wake age, a little over half a revolution, and fixes its sense: with the plate the blade-2 vortex always closes on
the blade-1 vortex, and only on the side past the plate. At $z/D = 0.10$ the plate meets the vortex at a wake
age of $300^\circ$, before the pairing sets in even with the plate ($400$--$470^\circ$): the vortices arrive evenly
spaced, and the arrival-time difference at the leading edge stays below $1^\circ$ (figure~\ref{fig:tone_source}\textit{e}),
against $9$--$14^\circ$ at $z/D = 0.25$. On the side where the vortices approach the plate the opposite
holds: there the spread of the gap fraction, a measure of irregular spacing that ignores which blade leads, stays
at or below that of the isolated wake (0.024 against 0.055 at wake ages $540$--$630^\circ$), while past the plate it
grows faster (0.096; 0.25 against 0.08 at $720$--$810^\circ$). The plate thus delays pairing on one side and
advances it on the other.

That the advanced pairing locks to the blades depends on the number of blades. Alternating gaps repeat after every
second vortex, which for a two-bladed rotor is one revolution: the same blade can shed the lower vortex of every
pair, and a body fixed in the laboratory frame, met once per revolution by each vortex, can select which. With an
odd number of blades a pattern that repeats every second vortex cannot repeat with the same blades every
revolution: each blade would have to shed the lower vortex in one revolution and the upper one in the next. A
body that every vortex meets in the same way each revolution cannot select such a pattern, so it can delay or
promote pairing but not fix which vortex leads. The isolated values rest on two instants, and the late
wake of either case depends on how well the grid preserves the vortices at large wake age, so the onset age of the
isolated wake is less certain than the difference between the two wakes at the same age. How the plate acts on the
wake upstream of its leading edge, through its own induced flow or through the alternating load of the vortices
already cut, is not determined by these data. A comparison of the growth of $\gasym$ with the growth rate of the
pairing instability of two interlaced helices \citep{quaranta2019} would be the natural test and remains to be
made.

\subsection{The link: one vortex end is bent over at the wall}\label{sec:bend}

\begin{figure}
\centering
\includegraphics[width=\textwidth]{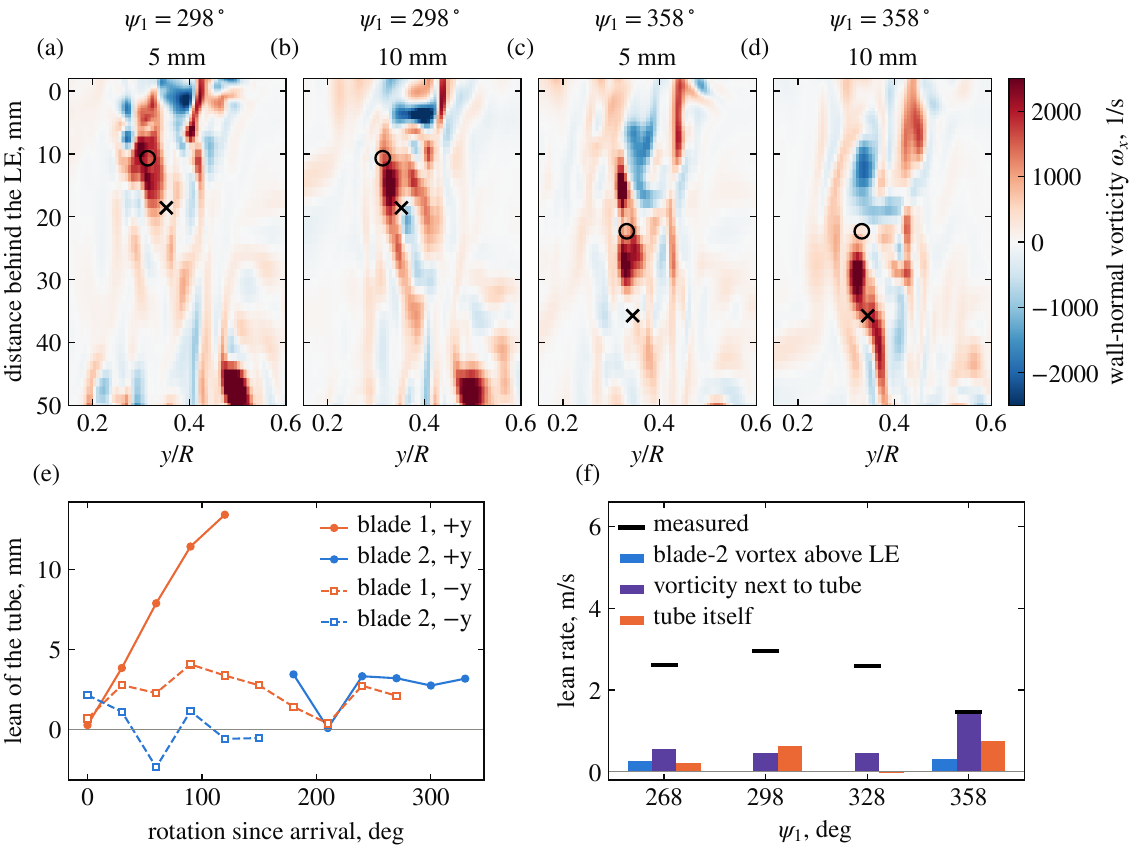}
\caption{Bending of the end of the blade-1 vortex, $z/D = 0.25$, inboard face, side $y > 0$.
(\textit{a}--\textit{d}) Wall-normal vorticity 5 and 10\,mm from the wall at $\psi_1 = 298^\circ$ and $358^\circ$;
circle: blade-1 vortex end in the 5\,mm plane; cross: the same tube in the 10\,mm plane. (\textit{e}) Lean of
each of the four vortex ends against rotation since arrival. (\textit{f}) Rate of lean of the blade-1 tube: from
the stored instants, and the parts induced by the blade-2 vortex above the leading edge, by the vorticity next to
the tube and by the tube itself.}
\label{fig:bend}
\end{figure}

The remaining step is from alternating gaps to the loss of one footprint. Figure~\ref{fig:bend}(\textit{a}--\textit{d})
shows the wall-normal vorticity in two planes parallel to the inboard face, 5 and 10\,mm from it, on the side $y > 0$. A vortex
end that stands normal to the wall crosses both planes at the same chordwise position. The end of the blade-1
vortex does not: its crossing of the 10\,mm plane moves ahead of its crossing of the 5\,mm plane. The lean grows
from zero to 13\,mm within $120^\circ$ of rotation after its arrival, which puts the tube about $70^\circ$ from the
wall normal, while the other three ends, blade 2 on this side and both on the other, stay within 4\,mm
(figure~\ref{fig:bend}\textit{e}). The circulation of the bent end near the wall remains 0.25--0.31\,m$^2$\,s$^{-1}$
up to the last instant available. The vortex neither lifts off nor merges; it lies down along the wall, and a
vortex lying along a wall no longer makes the compact suction footprint of one standing on it.

What bends it was examined with the Biot--Savart law, with the wall as a plane of symmetry
(figure~\ref{fig:bend}\textit{f}). The approaching blade-2 vortex, the obvious candidate, induces at most
0.3\,m\,s$^{-1}$ of the measured rate of lean of 1.5--3\,m\,s$^{-1}$, so it is not the direct cause. The largest
identified part, 0.5--1.4\,m\,s$^{-1}$, comes from the vorticity next to the tube near the leading edge, together
with the curvature of the tube itself. These parts add up to about half of the measured rate. The remainder comes
from flow that this estimate does not represent, such as the flow around the leading edge and the shear of the
slipstream. The bending is thus established as a kinematic fact, with a partial account of its dynamics.

\begin{figure}
\centering
\includegraphics[width=0.95\textwidth]{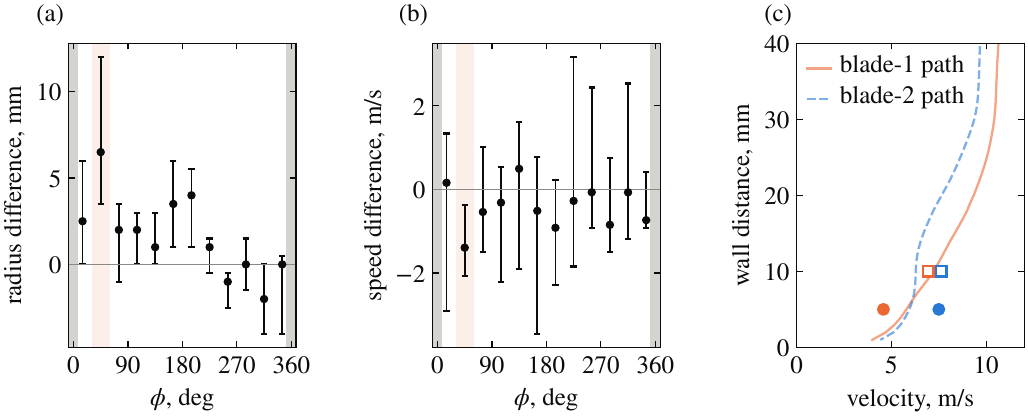}
\caption{Approach of the two vortices to the plate, $z/D = 0.25$. (\textit{a}) Radial position of the blade-1 core
minus that of the blade-2 core at the same depth ($z/D = 0.20$--0.25), in $30^\circ$ sectors; positive: blade 1
further from the axis, nearer the plane of the inboard face. (\textit{b}) The same for the descent speed. Symbols:
medians of all cores; bars: range of the differences between single instants (each blade-1 instant against
each blade-2 instant); grey: plate; shaded: sector $\phi = 30$--$60^\circ$, just past the
plate on the side $y > 0$. (\textit{c}) Mean chordwise velocity against distance from the inboard face on the
path of the blade-1 vortex (0--40\,mm behind the leading edge) and of the blade-2 vortex (40--100\,mm), with the
chordwise speeds of the blade-1 (orange) and blade-2 (blue) tubes 5\,mm (filled) and 10\,mm (open) from the
wall.}
\label{fig:approach}
\end{figure}

Why blade 1 and not blade 2 follows from the spacing (figure~\ref{fig:approach}). In the sector just past the
plate, the blade-1 vortex reaches the depth of the leading edge 6.5\,mm further from the axis than
the blade-2 vortex, that is, nearer the inboard face, and descends 1.4\,m\,s$^{-1}$ more slowly. A given
instant holds only one of the two vortices at this depth, so each blade-1 instant is compared with each blade-2
instant: all nine such pairs give blade 1 further out (by 3.5 to 12\,mm) and slower (by 0.4 to 2.1\,m\,s$^{-1}$). On the
side where the vortices approach the plate the offset is $-2$\,mm and the speeds are equal. This is what the orbit
of a pair requires: the older, lower vortex moves outwards and slows down while the younger one moves inwards and
speeds up. Next to the inboard face the mean chordwise velocity is
reduced in a layer about 25\,mm thick, from 10\,m\,s$^{-1}$ at 30\,mm to 7\,m\,s$^{-1}$ at 10\,mm and 4\,m\,s$^{-1}$
at 1\,mm, and it is nearly the same on the paths of the two vortices (5.8 and 5.9\,m\,s$^{-1}$ at 5\,mm). The
blade-1 tube roughly follows this shear: it moves at 4.6\,m\,s$^{-1}$ at 5\,mm and 6.9\,m\,s$^{-1}$ at 10\,mm, and
leans. The blade-2 tube moves at 7.5\,m\,s$^{-1}$ at both heights, 1.6\,m\,s$^{-1}$ faster than the mean flow at
5\,mm, and stays upright. The difference therefore lies in the velocity that the vortices induce on each other and
on themselves, not in the mean flow; what drives the foot of the blade-2 vortex is not shown by the data, because
its first $150^\circ$ near the leading edge are fragmented.

\begin{figure}
\centering
\includegraphics[width=\textwidth]{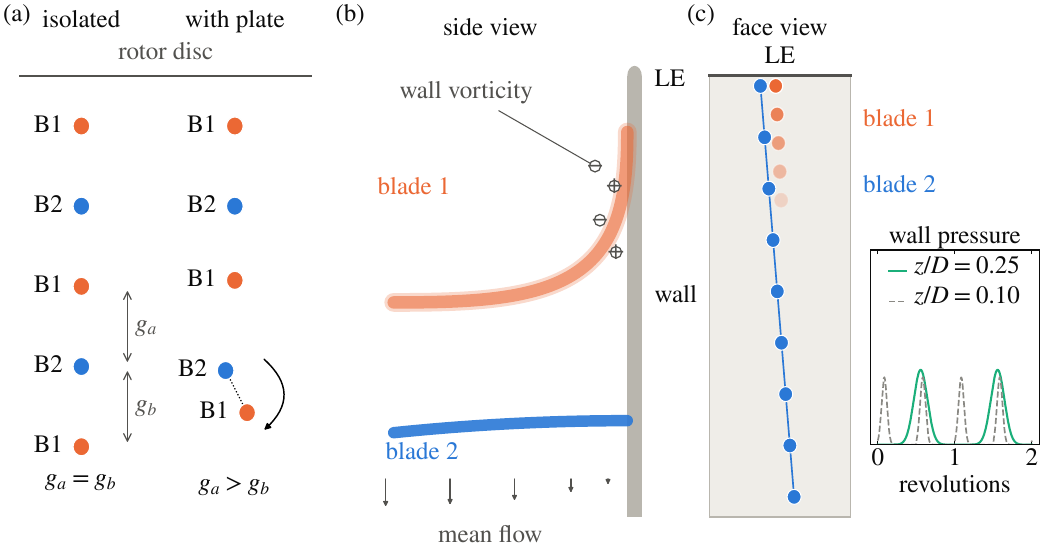}
\caption{Schematic of the origin of the half-$\fbpf$ tone at $z/D = 0.25$. (\textit{a}) Past the plate the younger
blade-2 vortex closes on the older blade-1 vortex below it and the pair begins to turn; the isolated wake keeps
$g_a = g_b$. (\textit{b}) Side view of the two cut ends on the inboard face: the blade-2 end stays normal to the
wall, the blade-1 end is bent over. (\textit{c}) Face view: the blade-2 footprint runs the chord, the blade-1
footprint fades within about 30\,mm, and the wall pressure on the path has one cycle per revolution (two at
$z/D = 0.10$). Symbols $+$ and $-$ in (\textit{b}): vorticity next to the tube at the wall; arrows: mean flow
along the chord, slower near the wall.}
\label{fig:chain}
\end{figure}

Figure~\ref{fig:chain} summarises the chain. The plate makes the gaps alternate; the older vortex of each pair
arrives nearer the wall and more slowly; its end is bent over against the wall and its footprint
is lost; the plate then carries one footprint per revolution on one side, and the force at the shaft frequency
radiates the tone.

\subsection{Steadiness and the role of a blade difference}\label{sec:steady}

\begin{figure}
\centering
\includegraphics[width=\textwidth]{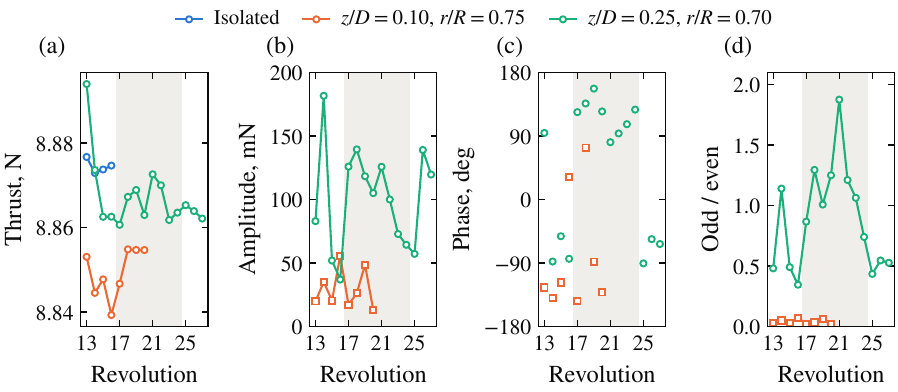}
\caption{Revolution-by-revolution history. (\textit{a}) Mean rotor thrust per revolution. (\textit{b}) Amplitude and
(\textit{c}) phase of the force normal to the plate at the shaft frequency. (\textit{d}) Ratio of the odd to the
even shaft harmonics of that force. Shading: revolutions in which the force at the shaft frequency keeps its sign
at $z/D = 0.25$.}
\label{fig:steady}
\end{figure}

A subharmonic state of a symmetric system has a mirror image, in which the roles of the two blades are exchanged,
and nothing in the simulation prefers one to the other. The history of the plate force shows both
(figure~\ref{fig:steady}). In revolutions 14--16 the phase of the shaft-frequency force is between $-50^\circ$ and
$-90^\circ$ and its amplitude falls from 180 to 40\,mN. During revolution 17 the sign of the arrival-time difference
changes, the phase moves to 120--$160^\circ$ and the amplitude settles at 105--140\,mN for revolutions 17--20. In
revolution 21 the phase shifts by about $40^\circ$, and the amplitude falls to 64\,mN by revolution 24. In
revolution 25 the arrival-time difference changes sign again, and in revolutions 26 and 27 the force is back at
120--140\,mN with the phase of revolutions 14--16: the flow has changed to its mirror image. The record
does not show either state to be permanent.

The level of the tone does not depend on the state. Averaged revolution by revolution over revolutions 21--27, which
contain both mirror states, the half-$\fbpf$ tone is 60\dB{}, the same as over revolutions 21--23. The average has
to be taken over the levels: the exchange of the blades shifts the signal by half a revolution, which reverses the
phase of this tone, so that it cancels in the mean pressure of the two states. The harmonics of $\fbpf$ do change:
over revolutions 25--27 the tones at $\fbpf$ and $2\fbpf$ are 74 and 68\dB{}, against 72 and 58\dB{} over
revolutions 21--23. The rotor thrust shows no trend: its mean per revolution
stays within $\pm0.07$\,\% from revolution 15 onwards.

The blades of the experiment are not identical: the isolated rotor radiates a half-$\fbpf$ tone of 54\dB{}, and the
two measured tip vortices differ in their induced velocity. A loading difference of 7\,\% between the blades reproduces this tone
(table~\ref{tab:tones} and figure~\ref{fig:spectra}\textit{a}). Applied to the case $z/D = 0.10$, the same
difference gives 52, 49, 51 and 43\dB{} at 0.5, 1.5, 2.5 and $3.5\fbpf$, against 52, 47, 46 and 48\dB{} measured;
there the odd harmonics come from the unequal strength of two interactions that are otherwise alike, with gaps that do not alternate. At
$z/D = 0.25$ it changes the half-$\fbpf$ tone from 60 to 63\dB{} if the stronger blade is the one whose
footprint survives, and to 56\dB{} if it is the other, because the seed then adds to the tone of the wake
in phase or against it. The measured level is 63\dB{}. Two conclusions follow. First, a blade difference of the
size indicated by the isolated measurement explains the half-$\fbpf$ tones of the isolated rotor and of the
shallow plate, but accounts for only 54\dB{} of the 63\dB{} measured with the deep plate; the remainder requires
the alternating gaps. Secondly, in the experiment a blade difference would decide which of the two mirror states is
taken and could hold it. The measured half-$\fbpf$ peak is consistent with this: it is two to three bins of 4.9\,Hz
wide, as narrow as the peak at $\fbpf$, which suggests that its phase holds over about twelve revolutions or more,
against eight in the simulation. The superposition used here cannot show this; a simulation with one blade pitched by
about $0.5^\circ$ could.

\section{Broadband noise}\label{sec:broadband}

\subsection{Levels and components}\label{sec:bblevels}

\begin{figure}
\centering
\includegraphics[width=\textwidth]{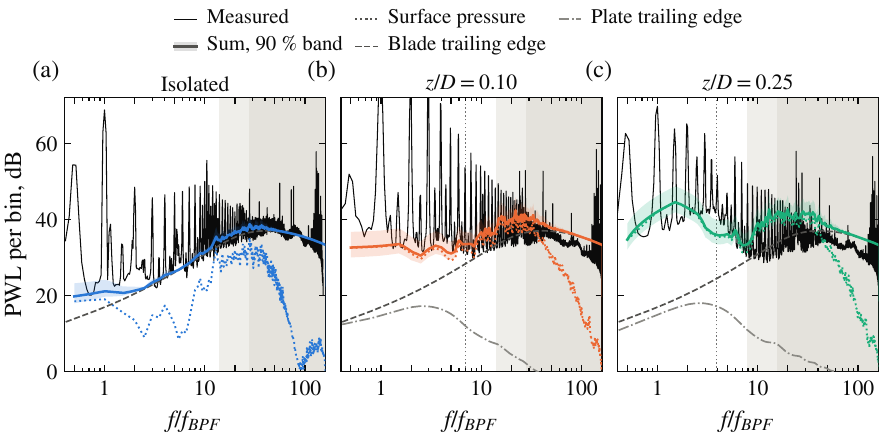}
\caption{Broadband sound power per 4.9\,Hz bin and its components: (\textit{a}) isolated rotor, (\textit{b})
$z/D = 0.10$, (\textit{c}) $z/D = 0.25$. Thin black line: measured \citep{karimian2023}, tones included and clipped
at the top. Dotted: surface-pressure (Ffowcs Williams--Hawkings) broadband. Dashed and dash-dotted: trailing-edge
noise of the blades and of the plate. Solid line and band: sum, with the 90\,\% interval of the surface-pressure
part. Light and dark shading: convected structures are resolved by 4--8 and by fewer than 4 cells of the 1.34\,mm
grid; dotted vertical line: 8-cell limit of the coarser aft part of the plate grid. Convection speed for these
limits: 18\,m\,s$^{-1}$, the upper slipstream speed, in (\textit{a},\textit{b}); 10\,m\,s$^{-1}$, the upper end of
the speeds measured next to the plate (figure~\ref{fig:approach}\textit{c}), in (\textit{c}).}
\label{fig:bb}
\end{figure}

Figure~\ref{fig:bb} compares the broadband part with the measurement up to $150\fbpf$, and table~\ref{tab:bb}
lists levels in frequency bands; the measured level in a band is the median over the bins between the tones. For
the isolated rotor the pressure on the blade surfaces contributes little, and the model of turbulent-boundary-layer
trailing-edge noise \citep[a source reviewed by][]{lee2021} gives the level: the sum is within 1.5\dB{} of the measurement from 2 to $120\fbpf$. Between 1 and $2\fbpf$ it is 4\dB{} low.

\begin{table}
\centering
\begin{tabular}{lcccccc}
\toprule
 & \multicolumn{2}{c}{Isolated} & \multicolumn{2}{c}{$z/D = 0.10$} & \multicolumn{2}{c}{$z/D = 0.25$} \\
$f/\fbpf$ & Predicted & Measured & Predicted & Measured & Predicted & Measured \\
\midrule
1.1--1.9 & 21 & 25 & 33 & 35 & 44 & 39 \\
2--6     & 25 & 26 & 32 & 35 & 39 & 41 \\
6--14    & 32 & 31 & 35 & 33 & 38 & 31 \\
14--28   & 37 & 35 & 40 & 36 & 41 & 34 \\
28--60   & 38 & 37 & 39 & 36 & 40 & 34 \\
\bottomrule
\end{tabular}
\caption{Broadband sound power per 4.9\,Hz bin in frequency bands, dB re 1\,pW. Predicted: mean of the sum of the
surface-pressure broadband and the trailing-edge noise model. Measured: median of the bins between the tones.}
\label{tab:bb}
\end{table}

With the plate the measured broadband between 2 and $6\fbpf$ rises above that of the isolated rotor by 9\dB{} at
$z/D = 0.10$ and by 15\dB{} at $z/D = 0.25$; the predicted rise is 7 and 14\dB{} (table~\ref{tab:bb}). In the
plate cases the pressure on the surfaces now carries the level up to about $30\fbpf$, where the trailing-edge noise
of the blades takes over; the trailing-edge noise of the plate is negligible. The grid limits the frequencies that
the surface pressure can represent: structures next to the plate are resolved by eight cells per wavelength up to
about $7\fbpf$ at $z/D = 0.10$ and 4--$8\fbpf$ at $z/D = 0.25$ (appendix~\ref{app:numerics}; shading in
figure~\ref{fig:bb}). A finer grid was beyond the computational resources available for this study, which
therefore concentrates on the broadband below $6\fbpf$, where the plate raises the level most. There the prediction
follows the measurement, except between 1 and $2\fbpf$ at $z/D = 0.25$, where it is 4--5\dB{} high; this
band depends on the record (appendix~\ref{app:acoustics}). Above $6\fbpf$ both plate cases are predicted too high, by
2--5\dB{} at $z/D = 0.10$ and 6--7\dB{} at $z/D = 0.25$, while the measured levels stay within 3\dB{} of
those of the isolated rotor. This range is not resolved by the present grid and is outside the scope of the
paper.

\subsection{Radiating surfaces}\label{sec:bbsources}

\begin{figure}
\centering
\includegraphics[width=\textwidth]{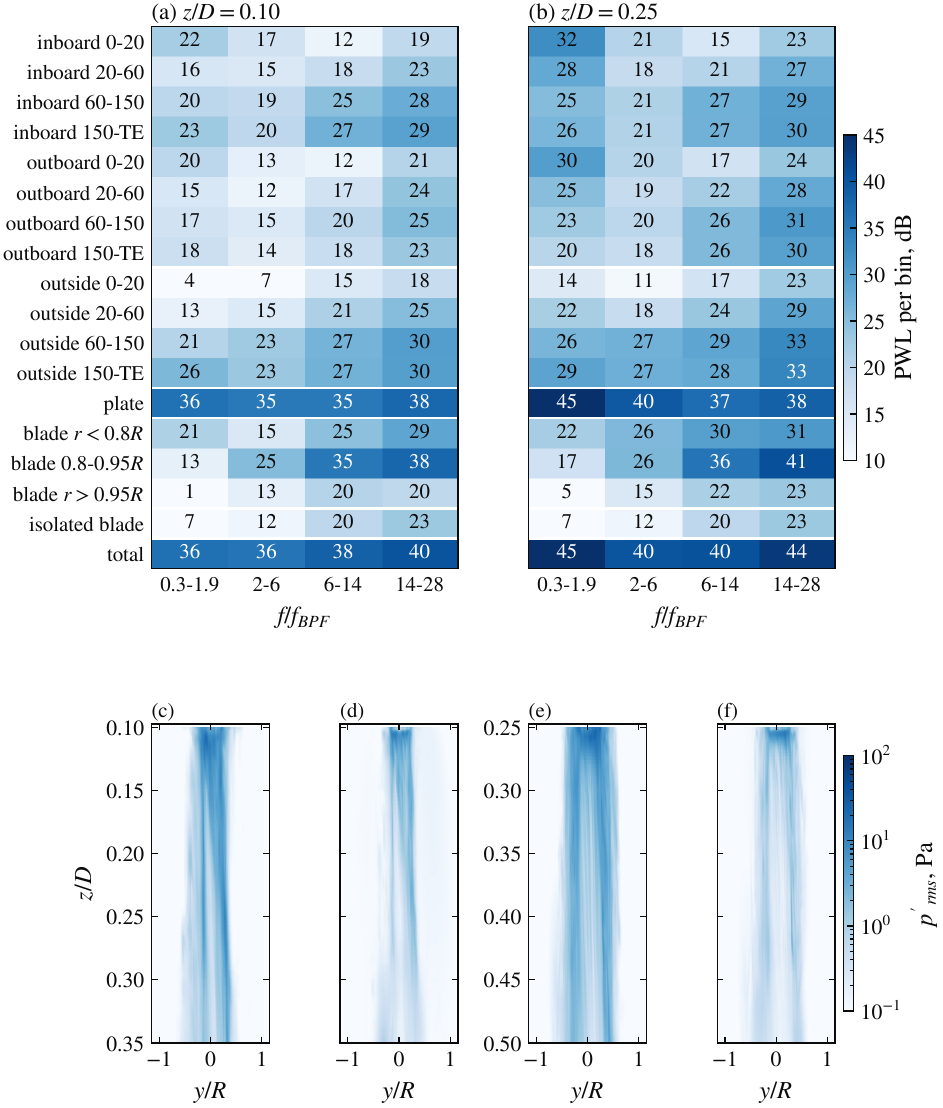}
\caption{Broadband sources. (\textit{a},\textit{b}) Broadband sound power per 4.9\,Hz bin (dB re 1\,pW) in four
frequency bands by region, for $z/D = 0.10$ and $0.25$: plate regions inside the slipstream on the inboard and
outboard faces in four chordwise bands (distance from the leading edge in mm; TE: trailing edge), plate outside
the slipstream, whole plate, blade loading in three radial bands, the outer band of the isolated rotor for
reference, and the total. (\textit{c}--\textit{f}) Root-mean-square
of the broadband wall pressure on the inboard face at 2--$6\fbpf$ and 6--$14\fbpf$, for $z/D = 0.10$
(\textit{c},\textit{d}) and $0.25$ (\textit{e},\textit{f}).}
\label{fig:bbsources}
\end{figure}

The surface integration was repeated for separate regions: the plate was divided into four chordwise bands, its
two faces, and the parts inside and outside the slipstream ($|y| < 0.1$\,m), and each blade into three radial
bands (figure~\ref{fig:bbsources}; revolutions 15--20, two-revolution windows). Below $6\fbpf$ the plate dominates in
both cases: 36 and 35\dB{} per bin at $z/D = 0.10$ in the bands below and above $2\fbpf$, against 25\dB{} or less
from the blades, and 45 and 40\dB{} at $z/D = 0.25$. Below $2\fbpf$ the strongest region is the first 20\,mm of the
chord inside the slipstream, on both faces. The wall-pressure maps of
figure~\ref{fig:bbsources}(\textit{c}--\textit{f}) show a concentration at the leading edge inside the slipstream
and streaks along the chord.

\begin{figure}
\centering
\includegraphics[width=0.9\textwidth]{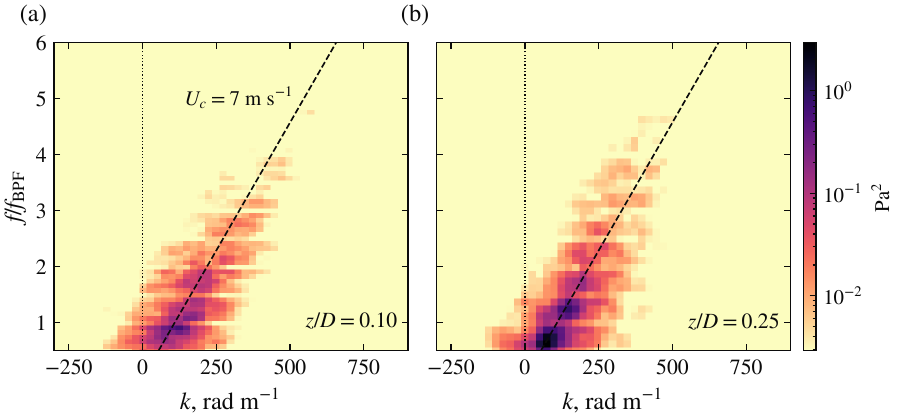}
\caption{Chordwise wavenumber--frequency spectrum of the broadband pressure difference between the two faces of
the plate, averaged over nine span stations with $|y|/R \le 0.4$: (\textit{a}) $z/D = 0.10$, (\textit{b})
$z/D = 0.25$. Positive $k$: pattern moving from the leading to the trailing edge. Dashed: convection at
7\,m\,s$^{-1}$; dotted: $k = 0$, the component in phase over the chord.}
\label{fig:kf}
\end{figure}

The levels of the separate regions are integrals over part of the surface, and they do not tell which region
radiates: a pressure pattern carried along a wall at subsonic speed makes no sound except where the surface, or
the integration, ends. Below $6\fbpf$ the chord is 0.1 to 0.55 acoustic wavelengths, so the plate radiates
through its net force, and between 2 and $6\fbpf$ the whole plate is 6--7\dB{} above the sum of the powers of its
regions: the regions add in phase. The chordwise wavenumber--frequency spectrum of the pressure difference
between the two faces separates the two parts of the wall pressure (figure~\ref{fig:kf}). About 70\,\% of its
energy between 2 and $6\fbpf$ lies on a ridge at a phase speed of 7\,m\,s$^{-1}$, the speed of the flow next to
the plate (figure~\ref{fig:approach}\textit{c}). This is the footprint of the debris of the cut vortices carried
along the faces. Its wavelength, 10--30\,mm, is much shorter than the chord, and it adds almost nothing to the
force. The force comes from the component in phase over the chord, at zero wavenumber, which holds about 1\,\% of
the energy. We attribute it to the response of the plate to the vortices as they are cut at the leading edge. It
is distributed over the chord: the first 20\,mm give 15--23\,\% of the power of the net force and the first 60\,mm
32--44\,\% (figure~\ref{fig:bbmap}\textit{d}).

\subsection{Loading of the plate and its coherence}\label{sec:bbplate}

The deeper plate is the louder one in the broadband between 1 and $6\fbpf$: by 5--7\dB{} in the measurement and by
7--11\dB{} in the prediction (table~\ref{tab:bb}). In the simulation the broadband part of the net force on the
plate in this range is 6.5\dB{} higher at $z/D = 0.25$ than at $z/D = 0.10$. Since the half-$\fbpf$ tone of this
case comes from the pairing of the vortices, one may ask whether the broadband does too, for instance through an
irregular motion of whole vortices from one revolution to the next.

\begin{figure}
\centering
\includegraphics[width=\textwidth]{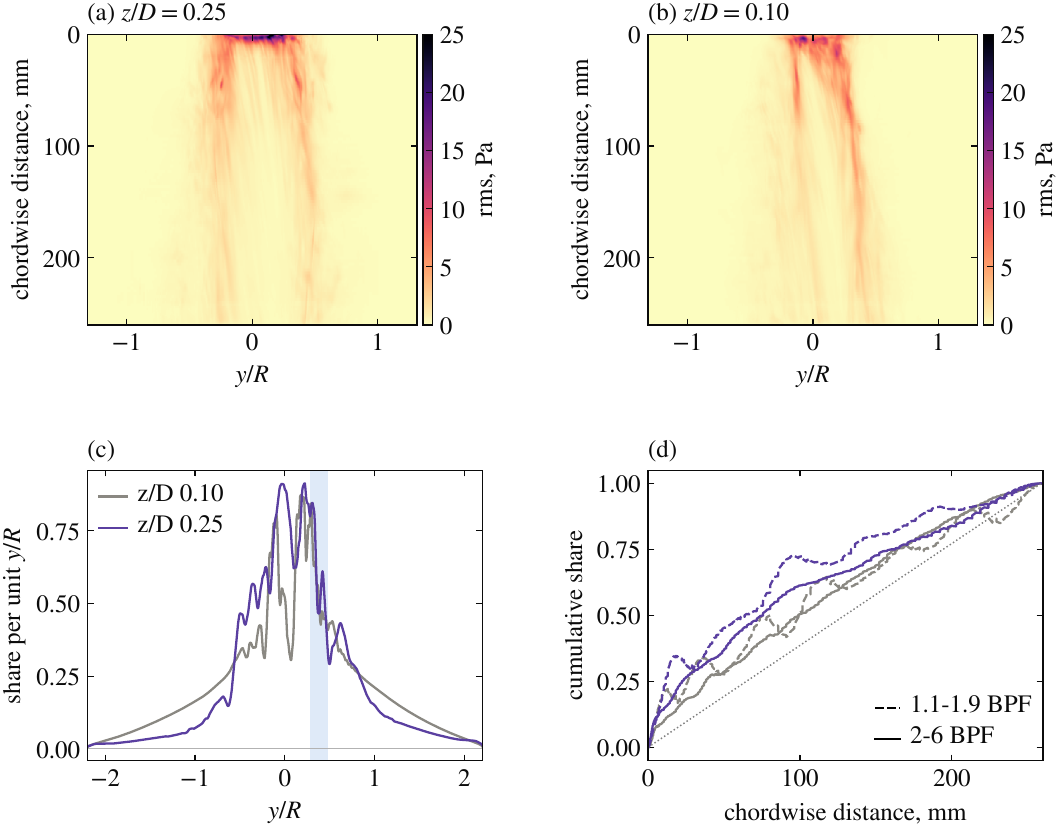}
\caption{Broadband loading of the plate. (\textit{a},\textit{b}) Root-mean-square of the broadband wall pressure at
2--$6\fbpf$ on the inboard face, $z/D = 0.25$ and $0.10$, on the same scale. (\textit{c}) Contribution of each
span station to the broadband power of the net force at 2--$6\fbpf$; shaded: path of the blade-2 footprint.
(\textit{d}) Contribution accumulated from the leading edge along the chord, 1.1--$1.9\fbpf$ (dashed) and
2--$6\fbpf$ (solid); colours as in (\textit{c}).}
\label{fig:bbmap}
\end{figure}

Two observations argue against it. First, the broadband loading is not where the tone is made
(figure~\ref{fig:bbmap}). It is spread along the leading edge and along both vortex paths, on both sides of the
plate, with about the same pattern as at $z/D = 0.10$ and twice the amplitude. The path of the blade-2 footprint,
which carries the tone, holds 12\,\% of the broadband force between 2 and $6\fbpf$, and its mirror image on the
other side holds 10\,\%.

\begin{figure}
\centering
\includegraphics[width=0.9\textwidth]{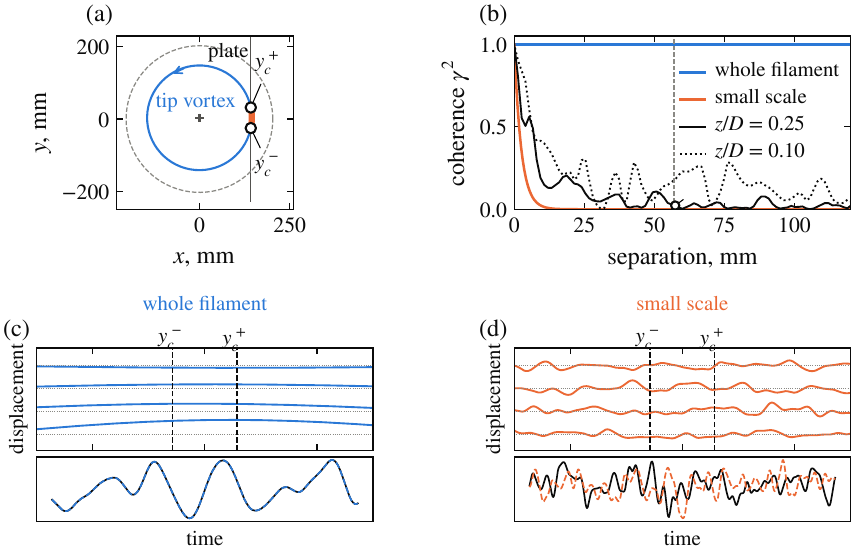}\\[4pt]
\includegraphics[width=0.9\textwidth]{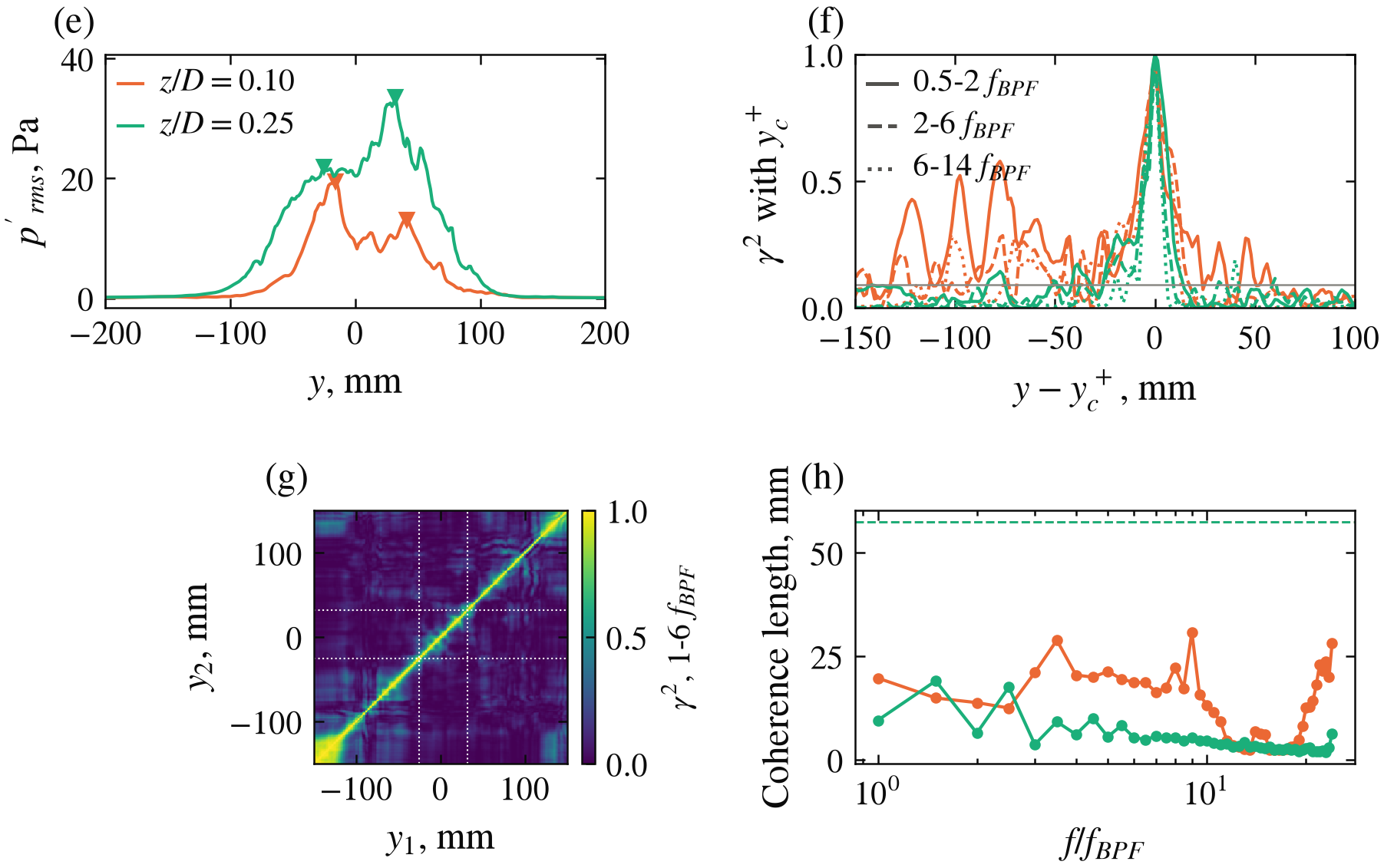}
\caption{Spanwise coherence of the broadband wall pressure along the leading edge. (\textit{a}) View from upstream
at the depth of the leading edge, $z/D = 0.25$, to scale: the vortex filament, drawn as a circle through the two crossings found in the
simulation, crosses the leading edge at $y_c^- = -25$\,mm and $y_c^+ = 32$\,mm. (\textit{b}) Coherence against spanwise separation expected for a motion of the whole filament and for
small-scale content, with the simulation. (\textit{c},\textit{d}) Illustration of the two cases: filament
displacement along the filament at four instants (upper) and the pressure at the crossings $y_c^-$ (solid) and
$y_c^+$ (dashed) against time (lower). (\textit{e}) Root-mean-square of the broadband wall pressure
(0.5--$6\fbpf$) 2\,mm behind the leading edge; triangles: crossings. (\textit{f}) Coherence with the pressure at the
crossing $y_c^+$ against separation in three frequency bands. (\textit{g}) Coherence between all pairs of span stations,
1--$6\fbpf$, $z/D = 0.25$. (\textit{h}) Coherence length against frequency; dashed: distance between the two crossings.}
\label{fig:coherence}
\end{figure}

Secondly, the loading is local along the span. A tip vortex crosses the leading edge at two points, on either side
of the mid-span (figure~\ref{fig:coherence}\textit{a}). If the broadband were the irregular motion of a whole
vortex, as pairing would impose, the wall pressure at the two crossings would be coherent; if it is the small-scale
content of the vortex, the coherence is lost over a distance of the order of the core
(figure~\ref{fig:coherence}\textit{b}--\textit{d}). At $z/D = 0.25$ the coherence between the two crossings is
0.02--0.04, at the level of the estimation bias, and the coherence length along the leading edge is 10\,mm at
$\fbpf$ and 5\,mm at $6\fbpf$, against 57\,mm between the two crossings of one vortex
(figure~\ref{fig:coherence}\textit{e}--\textit{h}). At $z/D = 0.10$, where the vortices are young and regular,
the coherence length is 13--20\,mm and the coherence between the crossings is 0.3 below $2\fbpf$. The
broadband of the deeper plate is therefore the local, small-scale loading by vortices that are one revolution
older and less regular when they are cut. It is a consequence of their age, not of the difference between the two
blades' vortices. The coherence lengths at $z/D = 0.25$ are only two to five cells of the grid and should be read
as upper bounds.

\section{Conclusions}\label{sec:conclusions}

The sound of a two-bladed hovering rotor with a thin plate edge-on in its slipstream was computed with identical
blades, with the leading edge of the plate at two depths, $z/D = 0.10$ and 0.25, and compared with the measurements of \citet{karimian2023}. The onset
of tip-vortex pairing was quantified with a gap asymmetry, the difference between the two blades in the relative
position of a vortex between its neighbours. Evaluated on instantaneous cuts, it detects the first closing of one
vortex on the other before the vortices visibly orbit each other, it is zero for a symmetric wake even when the
spacing shrinks with depth, and its sign tells which blade's vortex leads.

With the leading edge of the plate at a depth of $0.25D$, the simulation contains a tone at half the blade-passing
frequency, 60\dB{} against 63\dB{} measured, radiated by the plate as a compact dipole: a force of 0.12\,N at the
shaft frequency accounts for it. The tone exists because the two tip vortices are no longer equivalent. The plate
makes the gaps between them alternate on the side of the wake that has passed it, with a gap asymmetry of 0.09 there at the depth of
the leading edge, against 0.00 in the isolated wake, growing to 0.25 alongside the plate; this is the onset of pairing, without exchange of the vortices. The older vortex of
each pair reaches the plate nearer the wall and more slowly, and on one side of the plate its end is bent over to
about $70^\circ$ from the wall normal within a third of a revolution, so that its footprint is lost while that of
the younger vortex runs the chord. The plate then carries one footprint per revolution. With the leading edge at
$0.10D$ the plate meets the vortices before their spacing can change: there is no tone at the shaft frequency, and
the blade-passing tone rises by 9\dB{} (11\dB{} measured) because the plate radiates it. A difference of 7\,\% in
the loading of the two blades reproduces the half-$\fbpf$ tones measured for the isolated rotor and for the
shallow plate, but not the level measured for the deep plate without the contribution of the wake.

The broadband noise of the isolated rotor is trailing-edge noise of the blades, predicted within 1.5\dB{} from 2 to
$120\fbpf$. The plate adds a low-frequency part that it radiates itself through its net force. Most of
its broadband wall pressure is the footprint of vortex debris carried along the faces at about 7\,m\,s$^{-1}$, which
does not radiate; the sound comes from the small part that is in phase over the chord. The measured rise between 2 and
$6\fbpf$, 9 and 15\dB{} at $z/D = 0.10$ and 0.25, is predicted within 2\dB{}. The deeper plate is louder because it
cuts older, less regular vortices: the loading is spread along the leading edge and both vortex paths, and its
spanwise coherence length is a tenth to a sixth of the distance between the two points where one vortex crosses the leading edge, so it is not a motion of whole vortices.

\backsection[Acknowledgements]{The author thanks Mr Amin Karimian, Dr Chaitanya Paruchuri and Dr Phillip
Joseph of the University of Southampton for useful discussions on the experiments.}

\backsection[Funding]{This research received no specific grant from any funding agency, commercial or not-for-profit sectors.}

\backsection[Declaration of interests]{The author reports no conflict of interest.}

\backsection[Data availability statement]{The data that support the findings of this study are available from the corresponding author upon reasonable request.}

\backsection[Use of AI tools]{The author used Claude (Anthropic; Claude Opus 5.6; used from October to December 2026; publicly
available at \url{https://claude.ai}), a large language model, to write and run, under the author's direction, the
post-processing scripts used in this study, and to assist in editing the text. Every numerical result and statement in
the paper was examined and verified by the author, who takes full responsibility for its content. The model is not an
author of this work.}

\appendix
\setcounter{figure}{0}\renewcommand{\thefigure}{\thesection\arabic{figure}}%
\makeatletter\@addtoreset{figure}{section}\@addtoreset{equation}{section}\makeatother
\setcounter{equation}{0}\renewcommand{\theequation}{\thesection\,\arabic{equation}}%
\providecommand{\theHequation}{}\renewcommand{\theHequation}{app.\thesection\arabic{equation}}%
\providecommand{\theHfigure}{}\renewcommand{\theHfigure}{app.\thesection\arabic{figure}}

\section{Numerical details}\label{app:numerics}

The frequencies that the grids resolve are estimated from the cell size and the speed at which structures are
carried past the plate, 10--18\,m\,s$^{-1}$, the range between the momentum-theory slipstream speed and the peak
measured in the wake. With eight cells per wavelength, the requirement taken for the fifth-order
scheme, the 1.34\,mm cells resolve 0.9--1.7\,kHz (7--$14\fbpf$) and
with four cells 1.9--3.4\,kHz (16--$28\fbpf$). The cells of 2.1--2.7\,mm on the plate more than 60--100\,mm behind
the leading edge resolve 0.5--0.85\,kHz (4--$7\fbpf$) with eight cells. Next to the plate at $z/D = 0.25$ the
structures move at 5--10\,m\,s$^{-1}$ (the mean chordwise velocity 5--30\,mm from the inboard face and the speeds of
the vortex tubes, figure~\ref{fig:approach}\textit{c}); there eight cells reach 0.47--0.93\,kHz (4--$8\fbpf$) on the
1.34\,mm cells and 0.23--0.46\,kHz (2--$4\fbpf$) on the aft plate. The time step resolves 6.3\,kHz with 14 steps per period, the requirement taken for the optimised second-order backward
difference, so the grid sets the limit. The
shading in figure~\ref{fig:bb} uses 18\,m\,s$^{-1}$ in (\textit{a},\textit{b}), giving 14 and $28\fbpf$ and the
dotted line at $7\fbpf$, and 10\,m\,s$^{-1}$ in (\textit{c}), giving 8 and $15\fbpf$ and the dotted line at $4\fbpf$.

\section{Acoustic post-processing}\label{app:acoustics}

The repeatability of the record is measured by
the power of the difference between the periodic parts of two successive revolutions (first eight shaft
harmonics), relative to the mean power of these harmonics. It is $-32$ to $-34$\dB{} for the isolated rotor and
$-23$ to $-30$\dB{} at $z/D = 0.10$, so these cases repeat within a few per cent in amplitude. At $z/D = 0.25$ it
is $-7$ to $-12$\dB{} between revolutions 18 and 24 and $-3$\dB{} from revolution 24 to 25: the periodic state
changes from one revolution to the next, most at the change to the mirror state
(\S\,\ref{sec:steady}).

The lowest band of the broadband depends on the record. At $z/D = 0.25$ the periodic state itself changes slowly
(\S\,\ref{sec:steady}), and any such change is counted as broadband by the split of figure~\ref{fig:analysis}. The
spectra of this paper use revolutions 21--23. With revolutions 18--23 the broadband level between 0.5 and
$2\fbpf$ is 2\dB{} higher, because the longer record contains the change of phase in revolution 21, and with
revolutions 25--27 it is 6\dB{} higher, because they contain the change to the mirror state; the half-$\fbpf$ tone is
60\dB{} in both, and 58\dB{} over revolutions 22--24, the last three before that change. The interval drawn in figures~\ref{fig:spectra}
and~\ref{fig:bb} does not include this effect.

The seed of \S\,\ref{sec:acoustics} is built as follows. The loading noise of each blade is recomputed from the
sectional thrust and torque of the simulation as rotating point forces in 50 radial bins; for both blades together
this reproduces the blade-passing tone of the surface integration within 0.5\dB{}. The periodic part of the plate
signal at each observer is divided into two halves of a revolution, starting at the quietest instant of the signal
folded over half a revolution, and each half is assigned to one blade. The seed is $\delta_b$ times the sum of
the loading noise of the chosen blade and of its half of the plate signal. A blade-element estimate with the
effective angles of attack of the simulation gives a thrust difference of 12--16\,\% per degree of pitch on one
blade, so $\delta_b = 0.07$ corresponds to about $0.5^\circ$. A difference in timing instead of strength,
with one blade's interaction delayed, gives odd harmonics that grow with frequency and exceed the measured ones by
13--17\dB{} at $z/D = 0.10$; the measured odd harmonics are consistent with a difference in strength.

\bibliographystyle{jfm}
\bibliography{refs}

\end{document}